\documentclass[prb,aps,twocolumn,superscriptaddress,10pt]{revtex4-2}
\usepackage[utf8]{inputenc}
\usepackage[T1]{fontenc}
\usepackage{amsmath}
\usepackage{amsthm}
\usepackage{amsfonts}
\usepackage{setspace}
\usepackage{xr-hyper}
\usepackage{hyperref}
\usepackage{subfiles}
\usepackage{bm}
\usepackage{upgreek}
\usepackage{placeins}
\usepackage{dsfont}

\usepackage[percent]{overpic}
\usepackage{xcolor}

\usepackage{mathtools}

\DeclarePairedDelimiterX\braket[2]{\langle}{\rangle}{#1\,\delimsize\vert\,\mathopen{}#2}

\hypersetup{
  colorlinks = true,
  allcolors= blue,
}
\usepackage{tikz,pgfplots}
\usetikzlibrary{patterns}
\usetikzlibrary{fadings}
\usetikzlibrary{decorations.pathmorphing,patterns}
\tikzset{snake it/.style={decorate, decoration=snake}}
\usetikzlibrary{arrows, decorations.markings}
\pgfplotsset{compat=1.18}
\tikzset{
vecArrow/.style={
  thick,
  decoration={markings,mark=at position
   1 with {\arrow[scale=2,thin]{open triangle 60}}},
  double distance=1.4pt, shorten >= 10.5pt,
  preaction = {decorate},
  postaction = {draw,line width=1.4pt, white,shorten >= 4.5pt}
  },
innerWhite/.style={
  semithick,
  white,
  line width=1.4pt,
  shorten >= 4.5pt
  }
}

\definecolor{orange}{rgb}{1,0.5,0}

\DeclareMathAlphabet{\mathsfit}{\encodingdefault}{\sfdefault}{m}{sl}
\SetMathAlphabet{\mathsfit}{bold}{\encodingdefault}{\sfdefault}{bx}{sl}

\makeatletter
\usepackage{comment}
\let\wfs@comment@comment\comment
\let\comment\@undefined

\usepackage[final]{changes}
\let\wfs@changes@comment\comment
\let\comment\@undefined

\newcommand\comment{%
    \ifthenelse{\equal{\@currenvir}{comment}}
    {\wfs@comment@comment}
    {\wfs@changes@comment}%
}
\makeatother

\makeatletter
\@namedef{Changes@AuthorColor}{red}
\colorlet{Changes@Color}{red}
\setaddedmarkup{\textcolor{orange}{#1}}
\makeatother

\makeatletter
\newcommand\bibfootnote[2]{%
  \@ifundefined{bfn@#1}{%
    \stepcounter{footnote}%
    \expandafter\xdef\csname bfn@#1\endcsname{Note\thefootnote}%
    \begingroup
      \edef\@thefnmark{\csname bfn@#1\endcsname}%
      \let\@endnotelabel\@thefnmark
      \@endnotetext{#2}%
    \endgroup
  }{}%
  \expandafter\cite\expandafter{\csname bfn@#1\endcsname}%
}
\makeatother

\begin{document}

\expandafter\gdef\csname r@ssec:distribution_loss_details\endcsname{{SS1}{}{}{}{}}
\expandafter\gdef\csname r@ssec:combined_loss\endcsname{{SS1\,A}{}{}{}{}}
\expandafter\gdef\csname r@ssec:descriptor_dim_completeness\endcsname{{SS1\,B}{}{}{}{}}
\expandafter\gdef\csname r@eq:ACE_B_complex\endcsname{{SE7}{}{}{}{}}
\expandafter\gdef\csname r@ssec:w_matrix\endcsname{{SS1\,C}{}{}{}{}}
\expandafter\gdef\csname r@fig:sigma_median\endcsname{{SF1}{}{}{}{}}
\expandafter\gdef\csname r@eq:mmd\endcsname{{SE10}{}{}{}{}}
\expandafter\gdef\csname r@ssec:wasserstein_distance\endcsname{{SS1\,F}{}{}{}{}}
\expandafter\gdef\csname r@ssec:sm_alumina_references\endcsname{{SS1\,G}{}{}{}{}}
\expandafter\gdef\csname r@ssec:sm_interpolation\endcsname{{SS1\,H}{}{}{}{}}
\expandafter\gdef\csname r@ssec:rmc_ensemble\endcsname{{SS2}{}{}{}{}}
\expandafter\gdef\csname r@sec:sm_henderson_proofs\endcsname{{SS3}{}{}{}{}}
\expandafter\gdef\csname r@ssec:sm_henderson_setting\endcsname{{SS3\,A}{}{}{}{}}
\expandafter\gdef\csname r@eq:sm_site_energy\endcsname{{SE11}{}{}{}{}}
\expandafter\gdef\csname r@eq:sm_boltzmann\endcsname{{SE12}{}{}{}{}}
\expandafter\gdef\csname r@eq:sm_marginal\endcsname{{SE13}{}{}{}{}}
\expandafter\gdef\csname r@lem:sm_marginal_identity\endcsname{{S1}{}{}{}{}}
\expandafter\gdef\csname r@eq:sm_marginal_identity\endcsname{{SE14}{}{}{}{}}
\expandafter\gdef\csname r@eq:sm_kl\endcsname{{SE15}{}{}{}{}}
\expandafter\gdef\csname r@eq:sm_kl_boltzmann\endcsname{{SE16}{}{}{}{}}
\expandafter\gdef\csname r@eq:sm_boltzmann_entropy\endcsname{{SE17}{}{}{}{}}
\expandafter\gdef\csname r@eq:sm_gibbs_inequality\endcsname{{SE18}{}{}{}{}}
\expandafter\gdef\csname r@ssec:sm_henderson_theorem\endcsname{{SS3\,B}{}{}{}{}}
\expandafter\gdef\csname r@thm:sm_henderson\endcsname{{S2}{}{}{}{}}
\expandafter\gdef\csname r@eq:sm_kl_energies\endcsname{{SE19}{}{}{}{}}
\expandafter\gdef\csname r@ssec:sm_gauge\endcsname{{SS3\,C}{}{}{}{}}
\expandafter\gdef\csname r@ssec:sm_max_entropy\endcsname{{SS3\,D}{}{}{}{}}
\expandafter\gdef\csname r@cor:sm_max_entropy\endcsname{{S3}{}{}{}{}}
\expandafter\gdef\csname r@ssec:sm_descriptor_classes\endcsname{{SS3\,E}{}{}{}{}}
\expandafter\gdef\csname r@ssec:sm_linear_features\endcsname{{SS3\,F}{}{}{}{}}
\expandafter\gdef\csname r@cor:sm_linear\endcsname{{S4}{}{}{}{}}
\expandafter\gdef\csname r@ssec:sm_henderson_limits\endcsname{{SS3\,G}{}{}{}{}}
\expandafter\gdef\csname r@ssec:thermodynamic_reweighting_proofs\endcsname{{SS4}{}{}{}{}}
\expandafter\gdef\csname r@eq:boltzmann_average\endcsname{{SE21}{}{}{}{}}
\expandafter\gdef\csname r@eq:boltzmann_reweighting\endcsname{{SE22}{}{}{}{}}
\expandafter\gdef\csname r@eq:boltzmann_derivative\endcsname{{SE24}{}{}{}{}}
\expandafter\gdef\csname r@eq:pt_ur\endcsname{{SE31}{}{}{}{}}
\expandafter\gdef\csname r@eq:probability_reweighting\endcsname{{SE34}{}{}{}{}}
\expandafter\gdef\csname r@eq:first_order_energy\endcsname{{SE39}{}{}{}{}}
\expandafter\gdef\csname r@eq:reweighting_derivative_equation\endcsname{{SE41}{}{}{}{}}
\expandafter\gdef\csname r@eq:reweighting_integral_equation\endcsname{{SE42}{}{}{}{}}
\expandafter\gdef\csname r@eq:global_reweighting\endcsname{{SE43}{}{}{}{}}
\expandafter\gdef\csname r@eq:row_reweighting\endcsname{{SE45}{}{}{}{}}
\expandafter\gdef\csname r@eq:a2ii_region\endcsname{{SE49}{}{}{}{}}
\expandafter\gdef\csname r@eq:a2ii_taper\endcsname{{SE50}{}{}{}{}}
\expandafter\gdef\csname r@eq:a2ii_ubar\endcsname{{SE51}{}{}{}{}}
\expandafter\gdef\csname r@eq:a2ii_fit\endcsname{{SE52}{}{}{}{}}
\expandafter\gdef\csname r@eq:a2ii_weight\endcsname{{SE53}{}{}{}{}}
\expandafter\gdef\csname r@eq:a2ii_predict\endcsname{{SE54}{}{}{}{}}
\expandafter\gdef\csname r@eq:a_energy_derivative\endcsname{{SE64}{}{}{}{}}
\expandafter\gdef\csname r@eq:a_rho\endcsname{{SE73}{}{}{}{}}
\expandafter\gdef\csname r@ssec:carbon_lj_md_runs\endcsname{{SS5}{}{}{}{}}
\expandafter\gdef\csname r@eq:lj_shifted_force\endcsname{{SE80}{}{}{}{}}
\expandafter\gdef\csname r@eq:tau_int\endcsname{{SE81}{}{}{}{}}
\expandafter\gdef\csname r@tab:lj_runs\endcsname{{ST1}{}{}{}{}}
\expandafter\gdef\csname r@tab:carbon_runs\endcsname{{ST2}{}{}{}{}}
\expandafter\gdef\csname r@ssec:reweighting_numerics\endcsname{{SS6}{}{}{}{}}
\expandafter\gdef\csname r@eq:lj_radial_histogram\endcsname{{SE82}{}{}{}{}}
\expandafter\gdef\csname r@ssec:sm_environment_energy_distribution\endcsname{{SS6\,A}{}{}{}{}}
\expandafter\gdef\csname r@ssec:supplementary_data_thermo\endcsname{{SS6\,B}{}{}{}{}}
\expandafter\gdef\csname r@fig:thermodynamic_si1\endcsname{{SF2}{}{}{}{}}
\expandafter\gdef\csname r@ssec:structures_as_distributions\endcsname{{SS8}{}{}{}{}}
\expandafter\gdef\csname r@fig:thermodynamic_si2\endcsname{{SF3}{}{}{}{}}
\expandafter\gdef\csname r@fig:thermodynamic_si3\endcsname{{SF4}{}{}{}{}}
\expandafter\gdef\csname r@fig:thermodynamic_si4\endcsname{{SF5}{}{}{}{}}
\expandafter\gdef\csname r@fig:thermodynamic_si6\endcsname{{SF6}{}{}{}{}}
\expandafter\gdef\csname r@fig:DD_carbon_classes\endcsname{{SF7}{}{}{}{}}

\title{A generative algorithm for atomically heterogeneous materials}

\author{Kamil Iwanowski}
\affiliation{Department of Applied Physics and Applied Mathematics, Columbia University, New York (USA)}

\author{Michele Simoncelli}
\email{michele.simoncelli@columbia.edu}
\affiliation{Department of Applied Physics and Applied Mathematics, Columbia University, New York (USA)}

\begin{abstract}
Technologies ranging from quantum information processing to thermal insulation rely on functional materials that are heterogeneous at the atomic or nanometric scale. Quantitatively simulating their structures is a long-standing challenge because the timescales accessible to molecular dynamics are orders of magnitude shorter than experimental relaxation times, while generative diffusion models require extensive training and offer limited direct control over synthesis and growth conditions. Here, we introduce a generative algorithm for constructing atomic structures consistent with prescribed targets or experimental constraints. We prove that, at fixed atom number, composition, cell and temperature, the distribution of local atomic environment (LAE) descriptors uniquely determines the equilibrium ensemble, provided the LAE energies are functions of these descriptors.
We build on this theorem to evolve the distribution of atomic configurations toward the maximum-entropy ensemble consistent with prescribed LAE descriptor and site-energy distributions, without requiring a pretrained generative model.
To demonstrate our approach, we generate atomic structures of alumina layers with density gradients that are relevant for quantum information science and predict the structure of liquid carbon between 4500 and 8000~K from a single simulation at 6000~K. Overall, our approach paves the way for achieving greater control in the design of atomically inhomogeneous materials.
\end{abstract}
\maketitle

\section{Introduction}

\begin{figure*}[t]
  \centering
  \includegraphics[width=\textwidth]{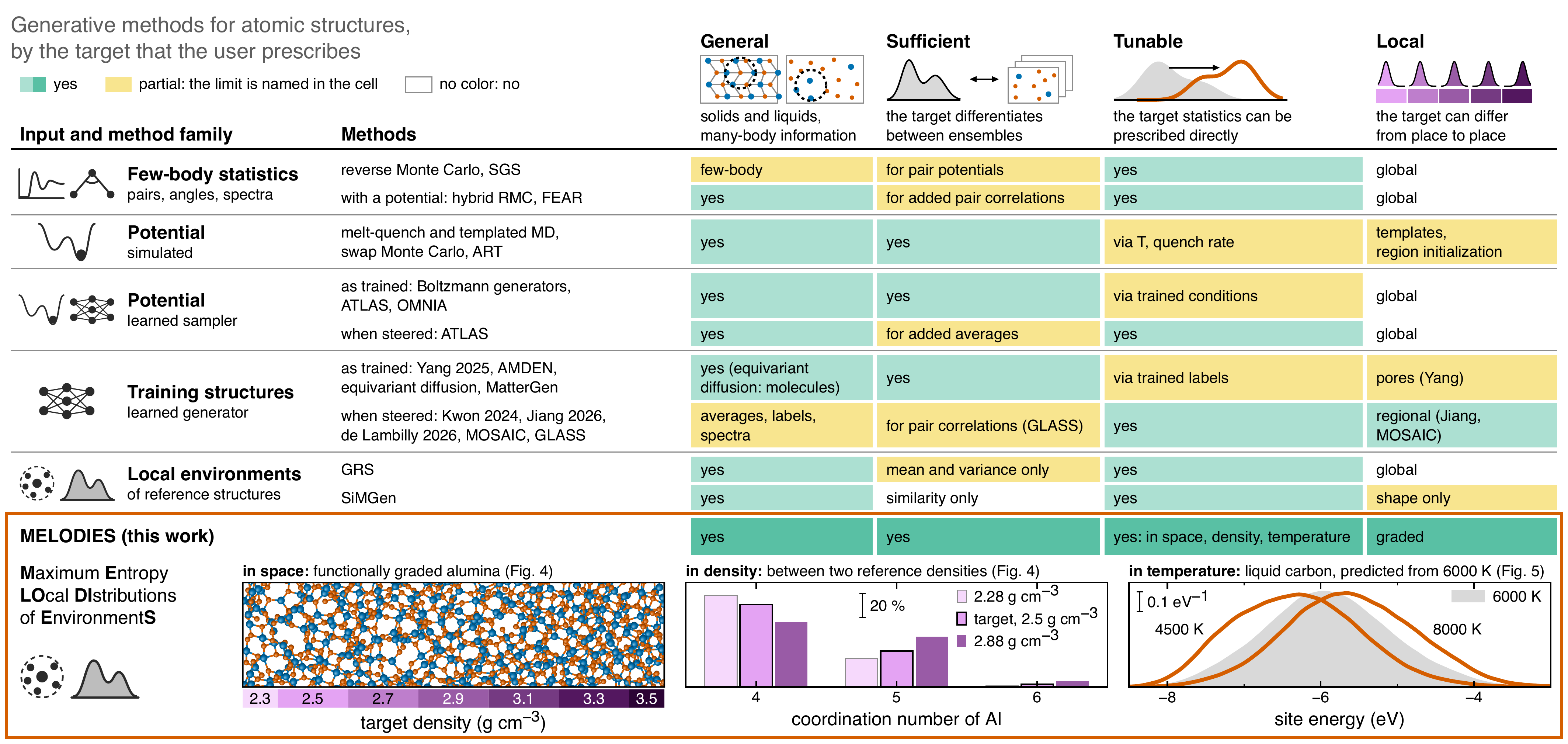}
  \caption{\label{fig:generative_classification}%
    Generative methods for atomic structures, evaluated by the target that the user prescribes.
    Rows: families of methods, by their input. A physical potential always counts as part of the target; learned methods are evaluated both as trained, where the target is the entire learned ensemble, and when steered, where it is only what the user adds during generation, e.g., a spectrum.
    We evaluate only the target, and not the accuracy of a method.
    Columns:
    \textbf{General}, the target can contain many-body information on the arrangement of atoms, in solids and in liquids;
    \textbf{Sufficient}, the target differentiates between any two equilibrium ensembles of site-energy potentials at the same conditions;
    \textbf{Tunable}, the target statistics can be prescribed directly, and not only through, e.g., the temperature or labels chosen before training;
    \textbf{Local}, regions of one structure can have different targets.
    The evaluations are explained in Methods Sec.~\ref{sec:methods_evaluation}.
    Our approach is the only one shown whose target has all four properties. We compare the full distributions of many-body descriptors, e.g., ACE~\cite{drautz_atomic_2019}, and prove their sufficiency in equilibrium (Sec.~\ref{sec:henderson_section}); we apply the same target to amorphous and heterogeneous solids.
    The bottom row shows how we vary the target distributions that define the Maximum Entropy LOcal DIstributions of EnvironmentS (MELODIES) ensemble (Sec.~\ref{sec:henderson_section}) and prescribe them separately in each region.
    In space: generated and relaxed alumina (Al in blue, O in orange), and the target density of each slab (see Fig.~\ref{fig:space_dependent_alumina_visualization} for the obtained density).
    In density: fractions of the Al atoms with 4, 5 and 6 neighbors within 2.35~\AA, in two references, and in the target at 2.5~g/cm$^3$, which is a mixture of both.
    In temperature: distributions of the site energies of liquid carbon, from MD at 6000~K (gray), and predicted from it at 4500 and 8000~K (orange).
    Methods: reverse Monte Carlo (RMC)~\cite{mcgreevy_reverse_1988}, special glass structures (SGS)~\cite{zhu_special_2024}, hybrid RMC~\cite{opletal_hybrid_2002}, force-enhanced atomic refinement (FEAR)~\cite{pandey_force-enhanced_2015}, melt-quench~\cite{vollmayr_cooling-rate_1996} and templated~\cite{waysenson_long_2026} molecular dynamics (MD), swap Monte Carlo~\cite{ninarello_models_2017}, activation-relaxation technique (ART)~\cite{barkema_event-based_1996}, Boltzmann generators~\cite{noe_boltzmann_2019}, ATLAS~\cite{cheng_atlas_2026}, OMNIA~\cite{cheng_omnia_2026}, Yang 2025~\cite{yang_generative_2025}, AMDEN~\cite{finkler_inverse_2026}, equivariant diffusion~\cite{hoogeboom_equivariant_2022}, MatterGen~\cite{zeni_generative_2025}, Kwon 2024~\cite{kwon_spectroscopy-guided_2024}, Jiang 2026~\cite{jiang_equivariant_2026}, de Lambilly 2026~\cite{lambilly_finetuning-free_2026}, MOSAIC~\cite{nadkarni_mosaic_2026}, GLASS~\cite{guo_generative_2026}, generalized representative structures (GRS)~\cite{goff_generalized_2024}, and SiMGen~\cite{elijosius_zero_2025}.
  }
\end{figure*}

Generative models have become a powerful tool for designing molecules and materials: they directly propose atomic structures with desired properties, e.g., proteins~\cite{ingraham_illuminating_2023}, inorganic crystals~\cite{zeni_generative_2025}, small molecules~\cite{hoogeboom_equivariant_2022} and amorphous solids~\cite{finkler_inverse_2026,yang_generative_2025}, or sample the equilibrium (Boltzmann) ensemble of a given potential~\cite{noe_boltzmann_2019,cheng_atlas_2026,cheng_omnia_2026,grenioux_boltzmann_2026}.
Once trained, they can be up to three orders of magnitude faster than conventional simulations~\cite{yang_generative_2025}.
These models describe entire structures, including their many-body order, but the user can change their target ensemble mostly through labels chosen before training, e.g., the cooling rate~\cite{yang_generative_2025,hu_graph_2026} or the average ring size~\cite{finkler_inverse_2026,hu_graph_2026}.
Other quantities can be set during generation, e.g., the composition or orientation of different regions~\cite{jiang_equivariant_2026,nadkarni_mosaic_2026}, averages or spectra~\cite{kwon_spectroscopy-guided_2024,lambilly_finetuning-free_2026,guo_generative_2026}.
These quantities determine the generated structures only partially, and this limitation is common among generative methods (Fig.~\ref{fig:generative_classification}): the statistics that a user can prescribe directly are mostly low-dimensional, e.g., distributions of pair distances~\cite{juhas_ab_2006} and bond angles~\cite{zhu_special_2024}, and different structures can share them~\cite{billinge_nanostructure_2010}.

This limitation is most important for heterogeneous disordered materials, whose structure changes in space, often over a few nanometers, which affects many technologies.
For example, the leakage current through the 1-nm-thick gate oxides of transistors increases by about a factor of 10 for every 0.1~nm of additional roughness~\cite{muller_electronic_1999}, and angstrom-scale variations in the thickness of amorphous aluminum-oxide barriers change the frequency of superconducting qubits~\cite{de_leon_materials_2021}.
This spatial variation can be measured~\cite{muller_electronic_1999} or introduced by design~\cite{tang_extra_2022}, but crystallographic methods cannot solve structures without long-range order~\cite{billinge_problem_2007,billinge_nanostructure_2010}, and constructing atomistic models with such a variation is difficult with conventional methods~\cite{hirata_atomic-scale_2016}.
In molecular dynamics (MD), the local structure of each region is usually not prescribed, but is the outcome of a simulated process, e.g., deposition or oxidation~\cite{caro_machine_2020,cyster_simulating_2021,fraile_depth-dependent_2027}, on timescales much shorter than in experiments.
Alternatively, homogeneous structures are joined~\cite{hirata_atomic-scale_2016} or modified, e.g., by removing atoms from one half of a metallic glass~\cite{tang_extra_2022}.
Reverse Monte Carlo (RMC) starts from the target instead, but its usual target, pair statistics~\cite{mcgreevy_reverse_1988}, is likely to be insufficient when many-body interactions are important~\cite{mcgreevy_reverse_2001}, and methods that combine such targets with a potential~\cite{opletal_hybrid_2002,pandey_force-enhanced_2015,zarrouk_molecular_2026} still prescribe one target for the entire structure.

A promising way to overcome these limits is to view a material as a collection of local environments, i.e., the arrangements of the neighbors around each atom.
The distribution of these environments is related to macroscopic properties. For example, order-of-magnitude variations in the thermal conductivity of disordered network solids can be predicted from how broad it is~\cite{iwanowski_bond-network_2025}.
Recent methods describe these environments with many-body descriptors~\cite{musil_physics-inspired_2021} to generate structures: generalized representative structures (GRS) match the mean and variance of the descriptors in small cells~\cite{goff_generalized_2024}, and SiMGen generates molecules by maximizing the similarity of their environments to a reference~\cite{elijosius_zero_2025}.
However, different distributions can have the same mean and variance, maximizing the similarity does not prevent many atoms from matching the same reference environment, and neither method has been used to set a different target in each region.

Here, we address these limitations by using the entire distribution of local environments as the target, where each environment is represented by its descriptor and by the contribution of its central atom to the energy (site energy).
We prove that in equilibrium this target is sufficient (atom-centred Henderson theorem, an analog of the theorem for pair potentials~\cite{henderson_uniqueness_1974}): for any potential whose site energies are functions of the descriptor, the distribution of local environments uniquely determines the Boltzmann ensemble.
This ensemble also has the maximum entropy among all distributions of atomic positions that have the same distribution of local environments, i.e., it explores as many configurations as possible.
We apply the same idea to amorphous and heterogeneous solids, which are not in equilibrium, but have their own distributions of local environments; there, this target is a modeling choice, which we validate on the generated structures.
Our target is general, sufficient, tunable and local: it contains many-body information, determines the equilibrium ensemble under the conditions of the theorem, and can be prescribed directly and separately in each region. To our knowledge, no other method prescribes a target that has all these properties (Fig.~\ref{fig:generative_classification}).
To approach the maximum-entropy ensemble consistent with the prescribed distributions, we introduce local-environment reverse Monte Carlo (LE-RMC), which does not require training a generator.

We first prove the theorem, and define a distance between distributions of local environments, which we use as the loss for LE-RMC.
We test the method on amorphous alumina, a disordered solid with two atomic species, and then interpolate its distributions of local environments with density and set them in space, to generate functionally graded alumina whose target density increases from 2.3 to 3.5~g/cm$^3$ over 7~nm, from cells with as few as 120 atoms.
For the Lennard-Jones liquid (a model system) and liquid carbon, we predict how these distributions evolve with temperature from simulations at a single temperature.
Ultimately, our results suggest that atomic structures can be designed by prescribing their local environments, paving the way for the controlled modeling of heterogeneous and functionally graded materials.

\section{Results}

\subsection{Atom-centred Henderson theorem}
\label{sec:henderson_section}

To generate atomic models of a reference material, we need to know which information is sufficient to recover its global distribution of atomic positions, $p(\bm{x})$, i.e., the probability of each configuration $\bm{x}$ of its $N$ atoms.
In equilibrium, this is the canonical (Boltzmann) ensemble, whose definition requires knowledge of the potential energy $U(\bm{x})$; without this knowledge, we would in general need entire structures of the material, i.e., samples of $p(\bm{x})$.
Here, we show that a simpler target is sufficient: the distribution of the descriptors of the atoms (descriptor distribution), which uniquely determines the Boltzmann ensemble of any potential that is a sum of site energies of these descriptors~\cite{behler_generalized_2007}, e.g., the machine-learned interatomic potentials (MLIPs) ACE~\cite{drautz_atomic_2019}, NEP~\cite{fan_neuroevolution_2021} and MACE~\cite{batatia_mace_2023}.

For these potentials, the potential energy and its Boltzmann ensemble are
\begin{equation} \label{eq:site_energy_ensemble}
  U(\bm{x}) = \sum_{i=1}^{N} \epsilon(\bm{q}_i(\bm{x})) , \quad
  p_{\beta}(\bm{x}) = \frac{e^{-\beta U(\bm{x})}}{Z_{\beta}} ,
\end{equation}
where $\epsilon$ is the site energy, $\beta = 1/(k_B T)$, $Z_{\beta}$ is the partition function, and $\bm{q}_i$ is the atom-centred descriptor of atom $i$, i.e., a vector that describes the species of the atom, and the species and arrangement of its neighbors within a finite range.
The descriptor distribution is the probability that a randomly chosen atom has the descriptor $\bm{q}$,
\begin{equation} \label{eq:descriptor_distribution}
  P(\bm{q}) = \Big\langle \frac{1}{N} \sum_{i=1}^{N} \delta \big( \bm{q} - \bm{q}_i(\bm{x}) \big) \Big\rangle ,
\end{equation}
where $\langle \cdot \rangle$ is the average over $p(\bm{x})$.
This average discards how the environments are arranged relative to each other, and therefore different global distributions of atomic positions can have the same descriptor distribution.
The average energy does not require this information, since the energy of a configuration depends only on how many of its atoms have each descriptor:
\begin{equation} \label{eq:energy_from_descriptors}
  \langle U \rangle = N \int d\bm{q} \, P(\bm{q}) \, \epsilon(\bm{q}) ,
\end{equation}
which holds for any distribution of atomic positions, Boltzmann or not.

We consider the Boltzmann ensembles of two such potentials, $U^{(1)}$ and $U^{(2)}$, defined on the same descriptor, with the same number of atoms, composition, periodic cell and temperature.
Equal ensembles trivially have equal descriptor distributions; the atom-centered Henderson theorem states that the converse also holds,
\begin{equation} \label{eq:henderson_theorem}
  P^{(1)}_{\beta}(\bm{q}) = P^{(2)}_{\beta}(\bm{q}) \;\; \Longleftrightarrow \;\;
  p^{(1)}_{\beta}(\bm{x}) = p^{(2)}_{\beta}(\bm{x}) ,
\end{equation}
and that in this case their potential energies differ only by a constant, and their site energies only by a gauge, i.e., a function whose sum over all atoms is constant [see Methods Eq.~(\ref{eq:methods_gauge})].
To prove the theorem, we use the Jeffreys divergence $J$, which is zero only if two distributions are equal; between two Boltzmann ensembles the partition functions in $J$ cancel, $J$ depends only on average energies, and with Eq.~(\ref{eq:energy_from_descriptors}) it becomes an integral over the descriptors:
\begin{equation} \label{eq:joint_marginal_divergence}
\begin{split}
  J(p^{(1)}_{\beta}, p^{(2)}_{\beta}) &= N \beta \int d\bm{q} \left( \epsilon^{(2)}(\bm{q}) - \epsilon^{(1)}(\bm{q}) \right) \\
  & \quad \quad \quad \quad \times \left( P^{(1)}_{\beta}(\bm{q}) - P^{(2)}_{\beta}(\bm{q}) \right) .
\end{split}
\end{equation}
Therefore, equal descriptor distributions give $J = 0$, and hence equal Boltzmann ensembles (see Methods Sec.~\ref{sec:proof_henderson_uniqueness} and SM Sec.~\ref{sec:sm_henderson_proofs} for the full proof, its conditions and its limits).

\begin{figure*}[t]
  \centering
  \includegraphics[width=\textwidth]{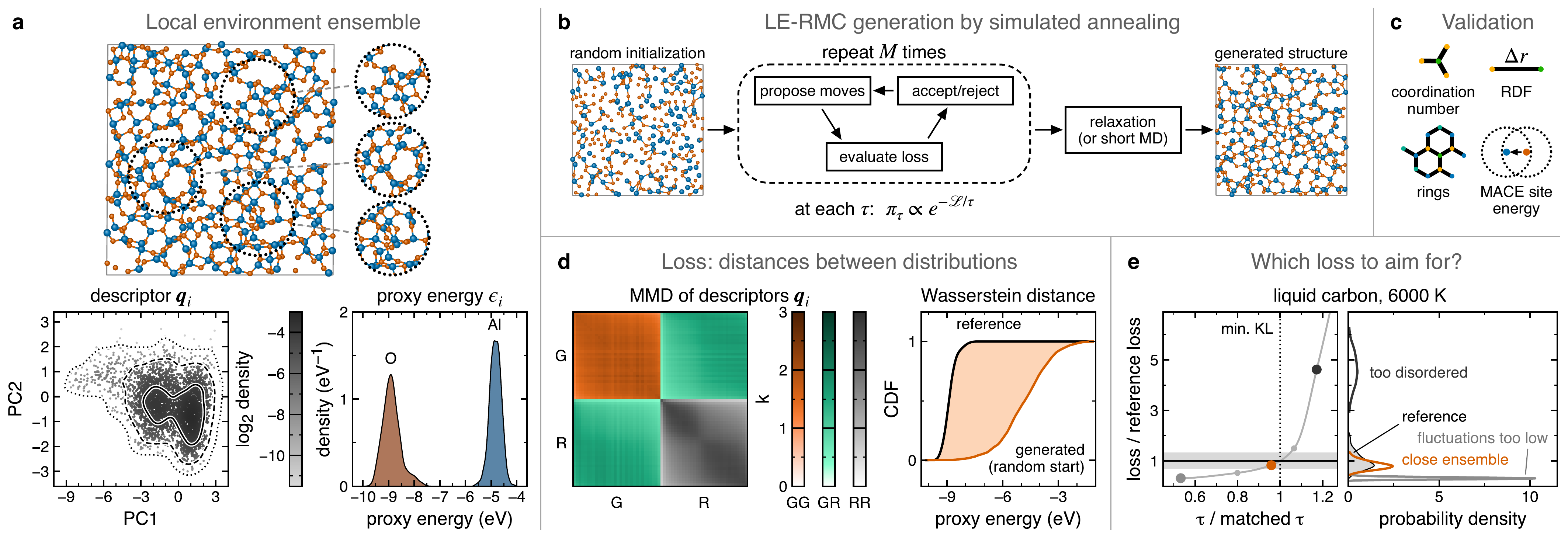}
  \caption{\label{fig:algorithm_explanation}%
    Framework for generating materials from distributions of local environments, shown for amorphous alumina (panels a, b and d) and liquid carbon (panel e).
    Panel \textbf{a}: Slice of a reference structure (Al in blue, O in orange) with 3240 atoms and three of its local environments (circles, schematic), and the distributions of the environments of this and a second reference structure with 7680 atoms, taken together: (left) descriptors $\bm{q}_i$ of the Al atoms, calculated from their O neighbors, along the first two principal components (PC1 and PC2, see Methods Sec.~\ref{sec:methods_alumina}), where the gray level is the density (logarithmic scale), and the contours enclose 50\% (solid), 90\% (dashed) and 99\% (dotted) of the distribution; (right) site energies $\epsilon_i$ from an ACE proxy of the MACE potential~\cite{harper_vibrational_2024} (proxy energies, see Methods Sec.~\ref{sec:methods_alumina}).
    Panel \textbf{b}: Generation with local-environment reverse Monte Carlo (LE-RMC): random moves of single atoms ($M$ in total) are accepted or rejected depending on the change of the loss $\mathcal{L}$ and on the fictitious temperature $\tau$, which is gradually lowered; at a fixed $\tau$, the generated structures follow the distribution $\pi_{\tau}$. For amorphous alumina, the obtained structure is then relaxed with MACE.
    Panel \textbf{c}: Properties used for validation: coordination numbers, radial distribution function (RDF) of the distances $\Delta r$ between atoms, rings, and site energies of the message-passing MACE potential.
    Panel \textbf{d}: The two terms of the loss for the random initial structure of panel b: (left) kernel similarity $k$ (sum of three Gaussians) between the descriptors of panel a in the generated (G) and reference (R) structures, sorted by PC1, where the averages over the four blocks give ${\rm MMD}^2 = \langle {\rm GG} \rangle + \langle {\rm RR} \rangle - \langle {\rm GR} \rangle - \langle {\rm RG} \rangle$; (right) cumulative distribution functions (CDFs) of the proxy energies of the O atoms in the generated (orange) and reference (black) structures, where the shaded area is the Wasserstein distance $W_1$.
    Panel \textbf{e}: Loss of the configurations of liquid carbon (2000 atoms) generated at different $\tau$, divided by the average loss of the configurations of an MD simulation at 6000~K (reference: black line; the gray band contains the central 68\% of them); here, the loss is the $W_1$ of the site energies.
    (Left) Average loss (points; the gray line is an interpolation) as a function of $\tau$, relative to the matched $\tau$, at which it equals the average loss of the reference and the Kullback-Leibler (KL) divergence between the reference and generated ensembles has its minimum (dotted line, see Methods Sec.~\ref{sec:rmc_annealing}).
    (Right) Distributions of the loss in the reference (gray area) and at three of the values of $\tau$ (large points in matching colors).
  }
\end{figure*}

The theorem compares only Boltzmann ensembles, but other distributions of atomic positions can have the same $P(\bm{q})$.
Among all of them, the Boltzmann ensemble has the largest entropy, $H(p) = - \int d\bm{x} \, p(\bm{x}) \ln p(\bm{x})$, i.e., it explores as many configurations as possible, as opposed to, e.g., reproducing a single matching configuration.
This follows from Eq.~(\ref{eq:energy_from_descriptors}): all distributions with the same $P(\bm{q})$ have the same average energy, and the Boltzmann ensemble has the largest entropy among all distributions with this average energy [see Methods Eq.~(\ref{eq:methods_max_entropy})]:
\begin{equation} \label{eq:melodies_ensemble}
\begin{split}
  p_{\beta} &= \mathop{\rm arg\,max}_{p \, : \; \langle U \rangle_{p} = \langle U \rangle_{\beta}} H(p) \\
  &= \mathop{\rm arg\,max}_{p \, : \; P_{p}(\bm{q}) = P_{\beta}(\bm{q})} H(p) .
\end{split}
\end{equation}
The first line requires knowledge of the energy function, while the second requires only the descriptor distribution for the same number of atoms, composition and cell.
In general, $P(\bm{q}) \not\propto e^{-\beta \epsilon(\bm{q})}$, for two reasons that we explain in Sec.~\ref{sec:temperature}.

We define the MELODIES ensemble (Maximum Entropy from LOcal DIstributions of EnvironmentS) as the maximum-entropy distribution of atomic configurations consistent with prescribed distributions of local atomic environments.
These distributions can be obtained from reference simulations and modified to incorporate experimental constraints or materials design specifications.

Similar theorems, in which a statistic determines a potential up to a constant, were proved by Hohenberg and Kohn for the ground-state density of electrons in an external potential~\cite{hohenberg_inhomogeneous_1964}, which Mermin extended to nonzero temperature~\cite{mermin_thermal_1965}; by Henderson for the pair correlation function and pair potentials, at a given density and temperature~\cite{henderson_uniqueness_1974}; by Rudzinski and Noid for the distributions of scalar variables, e.g., dihedral angles, and coarse-grained potentials that are sums of functions of these variables~\cite{rudzinski_coarse-graining_2011}; and by Wang et al.\ for the correlation functions of up to $n$ points and potentials with up to $n$-body terms~\cite{wang_sensitivity_2020}.
Here, we replace these many-body correlation functions by the distribution of a per-atom descriptor, in the same way as site-energy potentials replaced explicit $n$-body functions, whose cost scales as $N_c^{n-1}$ with the number of neighbors $N_c$, by a function of a per-atom descriptor~\cite{behler_generalized_2007}, which can include many-body terms at a cost linear in $N_c$~\cite{drautz_atomic_2019}.
This target is therefore faster to calculate.
To our knowledge, this theorem has not been stated before for site-energy potentials. It provides the basis for generating atomic structures with our approach.

We note that sufficiency is different from completeness, i.e., whether a descriptor distinguishes any two different environments~\cite{pozdnyakov_incompleteness_2020,nigam_completeness_2024}: the theorem requires only that the site energies are functions of the descriptor; environments with the same descriptor are then equivalent for the potential, and also for our method.
For example, the site energy itself is not complete, but its distribution is sufficient for its potential, while a complete descriptor is sufficient for any site-energy potential whose range does not exceed its cutoff (e.g., 9~\AA{} for the MACE potential of Sec.~\ref{sec:generation}; see SM Sec.~\ref{ssec:sm_descriptor_classes}, and Sec.~\ref{ssec:sm_linear_features} for potentials that require less information).
These results motivate us to represent a material by its distributions of local environments, both in equilibrium, where the theorem applies, and for amorphous solids, where this representation is a modeling choice, which we validate in Sec.~\ref{sec:generation}.
In the next section, we use this representation to define the distance between two materials, and introduce a generation method that lowers it.

\subsection{Distance between materials}
\label{sec:distance_section}

Two samples of the same amorphous solid have different atomic positions; therefore, to compare a generated structure with its reference, we need a distance between materials instead of between configurations.
This requires a representation of a material that is (i) sufficient, i.e., in equilibrium, equal only for materials with the same Boltzmann ensemble, and (ii) independent of the number of atoms in the unit cell~\cite{de_comparing_2016}; and a distance between two representations that is (iii) zero if and only if they are equal, (iv) reliable even for small reference structures, and (v) fast enough to be evaluated after every move of an atom.

We represent a material by its distributions of local environments [Fig.~\ref{fig:algorithm_explanation}(a)]: each atom is the center of one environment, described by its descriptor $\bm{q}$ and its site energy $\epsilon$, calculated with an interatomic potential; their distributions over all atoms are $P(\bm{q})$ and $P(\epsilon)$.
The distribution $P(\bm{q})$ satisfies requirement (i) for site-energy potentials under the same conditions, as it determines their Boltzmann ensemble (Sec.~\ref{sec:henderson_section}), and requirement (ii), as it is normalized by the number of atoms.
Since the site energy is a function of the descriptor, $P(\epsilon)$ is in principle redundant; we include it because in practice it is more sensitive to small displacements of the atoms (see SM Sec.~\ref{ssec:wasserstein_distance}).
These distributions restrict the possible arrangements of the atoms, but do not fix their exact positions; this freedom is deliberate, since the number of stable configurations grows exponentially with the number of atoms~\cite{stillinger_exponential_1999}, and many of them can have practically indistinguishable properties.

We define the distance between a generated structure (G) and its reference (R), which we call the loss, as
\begin{equation} \label{eq:material_distance}
\begin{split}
  \mathcal{L} &= \frac{1}{\mathcal{L}^0_{\bm{q}}} \, {\rm MMD}^2 \left[ P_G(\bm{q}), P_R(\bm{q}) \right] \\
  & \quad + \frac{w}{\mathcal{L}^0_{\epsilon}} \, W_1 \left[ P_G(\epsilon), P_R(\epsilon) \right] ,
\end{split}
\end{equation}
where $w$ is the relative weight of the two terms [Fig.~\ref{fig:algorithm_explanation}(d); see Methods Sec.~\ref{sec:material_distance} for the equations].
The Maximum Mean Discrepancy (MMD) uses Gaussian kernels to compare the similarity of environments between the two structures (GR) with that within each structure (GG and RR), and the Wasserstein distance $W_1$ is the area between the cumulative distributions of the site energies; both terms satisfy requirement (iii), i.e., they are zero if and only if the two distributions are equal.
To satisfy requirement (iv), we use the MMD for the descriptors, since it can be reliably estimated from a small number of environments even in high dimensions~\cite{gretton_kernel_2012}, and $W_1$ only for the one-dimensional site energies, since its convergence becomes slower with increasing dimension~\cite{panaretos_statistical_2019} [see Methods Eqs.~(\ref{eq:methods_mmd_rate}) and (\ref{eq:methods_wasserstein_rate})].
Both terms also satisfy requirement (v): after a move, only the environments that contain the moved atom have to be recalculated.
Finite samples of the same material have a nonzero distance; we therefore divide each term by its floor $\mathcal{L}^0$, i.e., its typical value between the reference and a sample of the reference with as many atoms as the generated structure.

Local environments have been used before to compare structures~\cite{de_comparing_2016}, also through the Wasserstein distance between the distributions of their environments, described by the distances to the nearest neighbors~\cite{widdowson_pointwise_2026}, and to generate them with reverse Monte Carlo, by making the environments of a structure similar to each other~\cite{cliffe_structural_2017}; in computer vision, images were generated without training by matching the distributions of their patches~\cite{elnekave_generating_2022}.
Two related approaches either match the moments of the descriptor distribution~\cite{goff_generalized_2024}, or maximize the similarity between the generated and reference environments~\cite{lu_driving_2022,elijosius_zero_2025}.
We improve on the former by using the full distribution, and on the latter by using a distance between distributions: the similarity to the reference is analogous to the GR term of the ${\rm MMD}^2$, while the GG term penalizes a structure that contains only the most common environments of the reference.
Closest to our idea, LoGAN trains a generator of structures with up to 18 atoms together with a second network, which learns to distinguish the generated from the reference environments, i.e., approximates the Wasserstein distance between their distributions~\cite{kovacs_logan_2024}; here, we calculate the distance directly, and the target can therefore be changed without training.
For potentials that are linear in the descriptor, the average descriptor determines the energy~\cite{swinburne_score_2025} and is sufficient (see SM Sec.~\ref{ssec:sm_linear_features}), while for arbitrary site energies the entire distribution is needed, since very different structures can have the same average~\cite{de_comparing_2016}.

To generate a material [Fig.~\ref{fig:algorithm_explanation}(b)], we start from random atomic positions and lower the loss with simulated annealing~\cite{kirkpatrick_optimization_1983}, i.e., random moves of single atoms are accepted or rejected with the Metropolis criterion at a gradually lowered fictitious temperature $\tau$ (see Methods Sec.~\ref{sec:rmc_annealing}).
For amorphous solids, we then relax the obtained structure with a potential; finally, we validate its properties [Fig.~\ref{fig:algorithm_explanation}(c)].
We call this method local-environment reverse Monte Carlo (LE-RMC), as it replaces the target of reverse Monte Carlo~\cite{mcgreevy_reverse_1988,mcgreevy_reverse_2001}, e.g., the pair correlation function, with the distribution of local environments.

The loss and $\tau$ determine which ensemble we generate: once equilibrated at a fixed $\tau$, LE-RMC samples the distribution $\pi_{\tau}(\bm{x}) \propto e^{-\mathcal{L}(\bm{x}) / \tau}$, which has the maximum entropy among all distributions with the same average loss.
This distribution approximates the MELODIES ensemble. In Eq.~(\ref{eq:melodies_ensemble}), the ensemble-averaged descriptor distribution matches the target exactly, whereas LE-RMC penalizes deviations from the target in each configuration.
Among the distributions $\pi_{\tau}$, the closest to the ensemble of the reference, as measured by the Kullback-Leibler divergence, is the one whose average loss equals that of the reference (matched $\tau$, see Methods Sec.~\ref{sec:rmc_annealing} for the proof).
Figure~\ref{fig:algorithm_explanation}(e) illustrates this for liquid carbon: at higher $\tau$, the generated configurations are too disordered, while at lower $\tau$ they have an average structure similar to that obtained with MD (see Methods Sec.~\ref{sec:rmc_annealing}), but fluctuate too little.
Matching the loss is therefore important for sampling an ensemble, e.g., of a liquid, since even a single configuration can match the average distributions, but not their fluctuations.
Even close to the matched $\tau$, the energy fluctuates less than in MD; a short MD simulation started from the generated configurations could correct this.
In contrast, for an amorphous solid we need only a single structure with realistic environments, and therefore a lower loss is also sufficient.

\begin{figure*}[htb]
  \centering
  \includegraphics[width=\textwidth]{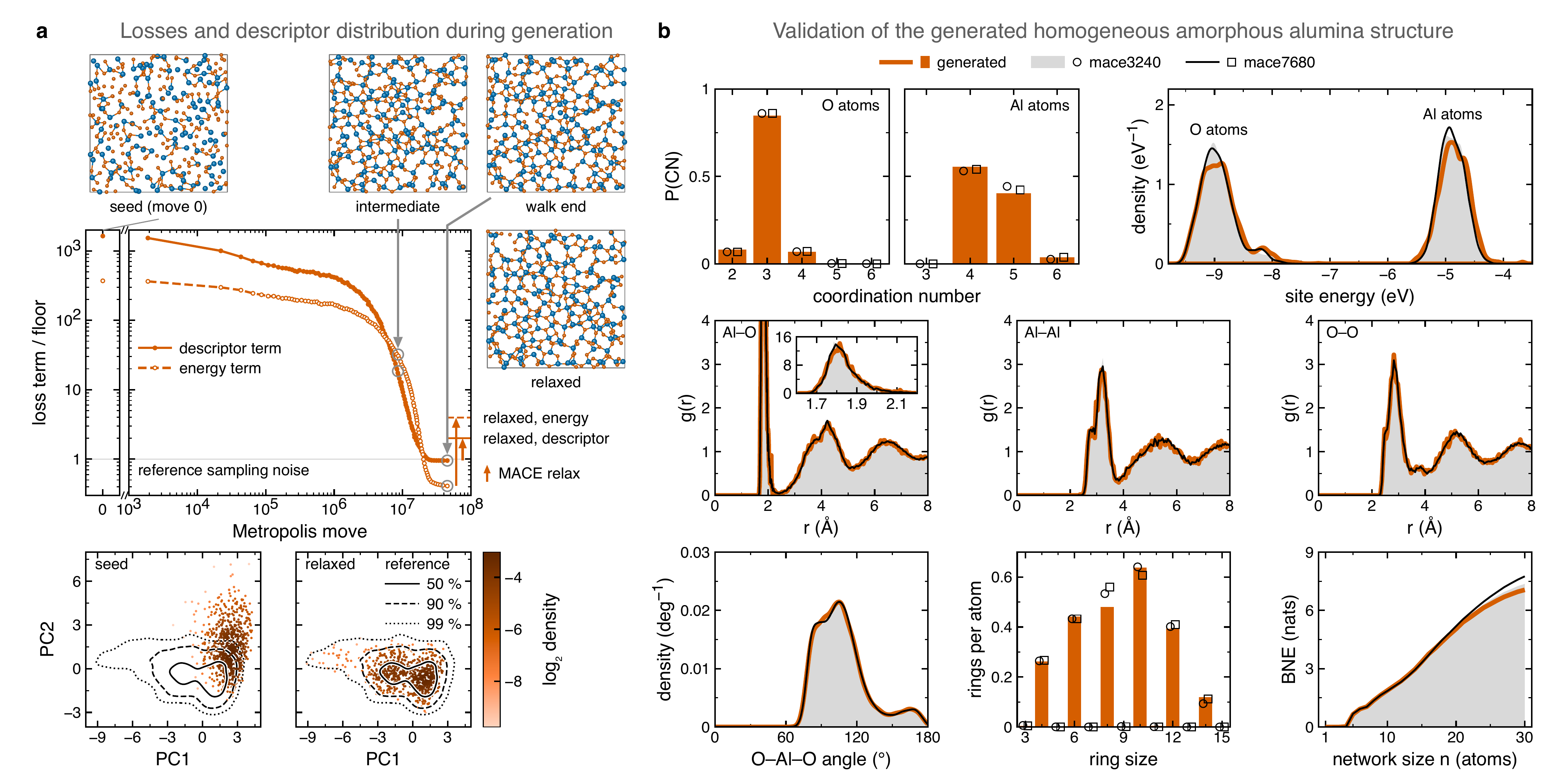}
  \caption{\label{fig:homogeneous_alumina_reconstruction}%
    Generation of homogeneous amorphous alumina with LE-RMC.
    Panel \textbf{a}: (top) Descriptor (solid) and energy (dashed, energies of the ACE proxy) terms of the loss, divided by their floors, as a function of the Metropolis move; the points at move 0 are the random initial structure, the gray line at 1 is the floor, i.e., the typical loss of a sample of the reference with the same number of atoms (reference sampling noise), and the orange arrows show the change of both terms during the relaxation with MACE.
    The gray circles and arrows mark the structures shown (Al in blue, O in orange, slices of 5~\AA): initial (seed), intermediate, at the end of the RMC (walk end), and relaxed.
    (Bottom) Descriptors of the Al atoms, calculated from their O neighbors, along the first two principal components (see Methods Sec.~\ref{sec:methods_alumina}), for the initial and relaxed structures; each point is one environment of the generated structure, colored by the density of these environments (logarithmic scale), and the contours enclose 50, 90 and 99\% of the reference distribution, as in Fig.~\ref{fig:algorithm_explanation}(a).
    Panel \textbf{b}: Validation of the relaxed structure (orange; 1985 atoms, 2.90~g/cm$^3$) against the two references~\cite{harper_vibrational_2024}, with 3240 (mace3240: gray area, circles) and 7680 atoms (mace7680: black line, squares) at 2.92~g/cm$^3$: fractions $P$ of atoms with each coordination number (CN, neighbors of any species within 2.35~\AA), site energies of MACE, radial distribution functions $g(r)$ (inset: first peak of Al-O), O-Al-O bond angles, primitive rings (size: number of Al and O atoms), and bond-network entropy (BNE)~\cite{iwanowski_bond-network_2025} of the local bond networks with $n$ atoms, calculated with all atoms of each structure.
  }
\end{figure*}

Since the reference enters through its distributions of local environments, we can modify these distributions to impose a different target in each region.
For example, a density profile measured experimentally or prescribed by design constrains the local structure without uniquely determining it. We can construct the target distribution in each region by interpolating between reference distributions at different densities.
In the next sections, we first validate LE-RMC on homogeneous alumina, and then vary the target across space, density and temperature.

\subsection{Generation of homogeneous and density-graded alumina}
\label{sec:generation}

\begin{figure*}[htb]
  \centering
  \includegraphics[width=\textwidth]{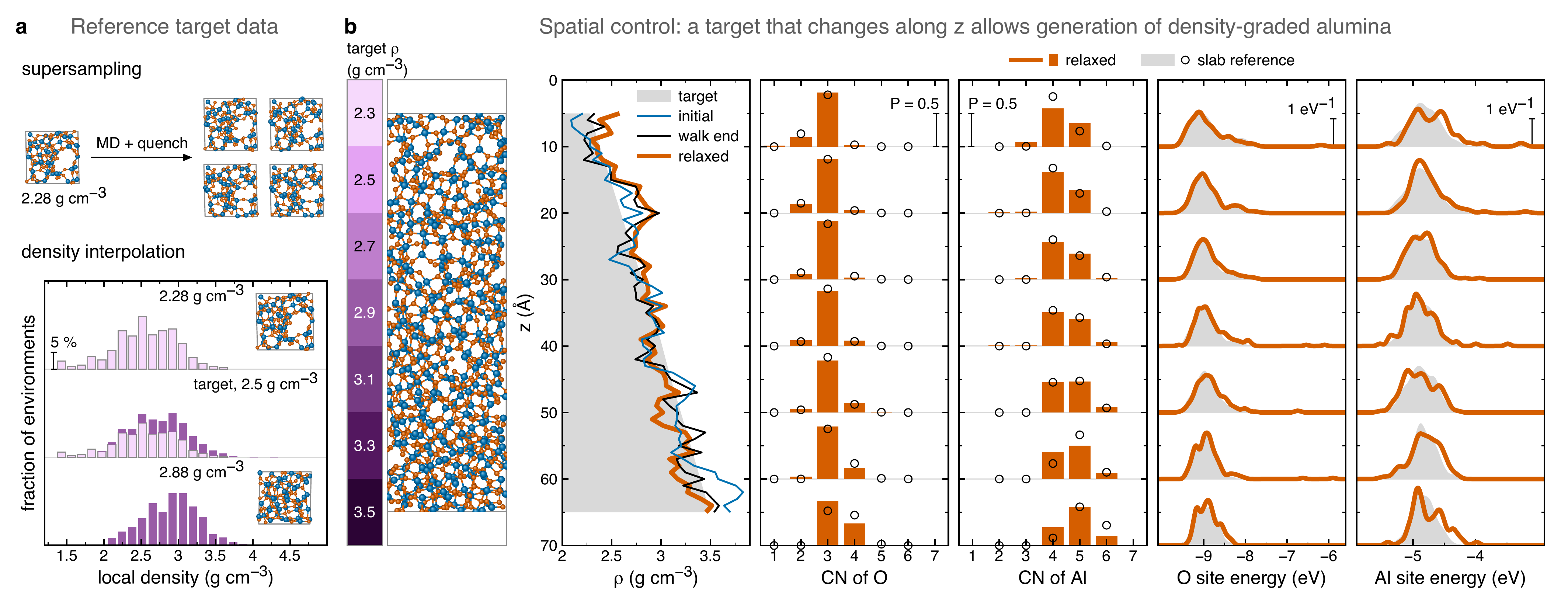}
  \caption{\label{fig:space_dependent_alumina_visualization}%
    Generation of density-graded amorphous alumina with LE-RMC.
    Panel \textbf{a}: Methods used to obtain the targets from periodic cells with 120 atoms~\cite{harper_vibrational_2024} (Al in blue, O in orange; see Methods Sec.~\ref{sec:methods_graded}). (Top) Supersampling: a cell is simulated with MACE at 1500~K, and its snapshots are quenched; we show four of the nine distinct structures obtained for the cell with 2.28~g/cm$^3$. (Bottom) Density interpolation: distributions of the local density within 3.6~\AA{} of each atom, for the supersampled cells with 2.28 and 2.88~g/cm$^3$, and for the target at 2.5~g/cm$^3$, which is a mixture of the first (light) and the second (dark).
    Panel \textbf{b}: (left to right) Target densities of the seven slabs (see Methods Sec.~\ref{sec:methods_graded} for the reference of each slab); relaxed structure (slice of 10~\AA); density $\rho$ along $z$, averaged over 5~\AA, of the initial structure (blue line), the structure at the end of the RMC (walk end, black line) and the relaxed structure (orange line), and the target (gray area: densities of the references, interpolated linearly between the centers of the slabs); distributions of the coordination numbers (CN) and MACE site energies of O and Al in each slab, for the relaxed structure (orange bars and lines) and the reference of the slab (open circles and gray areas).
    The vertical scale bars show a fraction of 5\% of the environments in panel a, and a fraction $P = 0.5$ of the atoms and a probability density of 1~eV$^{-1}$ in panel b.
    The cell is periodic along $z$; the 5~\AA{} closest to this boundary are not shown, and are not included in the distributions of the first and last slab.
  }
\end{figure*}

We test LE-RMC on amorphous alumina, a disordered solid with two species, for which a MACE potential and atomistic models with up to 7680 atoms are available~\cite{harper_vibrational_2024}.
Generation takes tens of millions of moves, for which MACE is too expensive; we therefore use (i) a descriptor based on the Atomic Cluster Expansion (ACE)~\cite{drautz_atomic_2019} with a short cutoff of 3.6~\AA{} and only 54 components for each species of the neighbors, which still distinguish small rearrangements of these neighbors, since their Jacobian has the maximum rank~\cite{pozdnyakov_local_2021}, and (ii) a linear model on this descriptor, fitted to the site energies of MACE (ACE proxy), for the site energies in the loss (see Methods Sec.~\ref{sec:methods_alumina}).
MACE is used to relax the generated structures, and for the site energies in their validation.

Figure~\ref{fig:homogeneous_alumina_reconstruction}(a) shows the generation of a structure with 1985 atoms, starting from random positions, with the atomistic models with 3240 and 7680 atoms as the references.
Within 45 million moves, both terms of the loss decrease by about three orders of magnitude, and fall below their floors (to 0.95 of the floor for the descriptors and 0.41 for the proxy energies), which is sufficient for generating a single structure (Sec.~\ref{sec:distance_section}).
The role of the generation is to bring the structure to an appropriate basin of the energy landscape, and the final relaxation ensures that it is an energy minimum of MACE.
Since the relaxation minimizes this energy and not the loss, both terms rise to a few times their floors (2.0 for the descriptors and 3.9 for the proxy energies); nevertheless, the descriptors, which initially lie mostly outside the contour that encloses 90\% of the reference, follow the reference distribution closely after the relaxation [Fig.~\ref{fig:homogeneous_alumina_reconstruction}(a), bottom].

Figure~\ref{fig:homogeneous_alumina_reconstruction}(b) compares the relaxed structure with its two references.
We successfully reproduce the features of the short-range order, i.e., the coordination numbers (on average 4.48 for Al and 2.99 for O, compared to 4.50 and 3.01 in the reference with 3240 atoms) and the bond angles, which involve only neighbors within the cutoff of the descriptor.
The order beyond this cutoff is a more stringent test: the radial distribution functions (RDF) are visually nearly indistinguishable from those of the references up to 8~\AA, and we also reproduce the medium-range order, i.e., the rings and the bond-network entropy (BNE)~\cite{iwanowski_bond-network_2025}, which measures how diverse the local bond networks are (7.06~nats for networks of $n = 30$ atoms, compared to 7.06 and 7.04 in the references, when we randomly select as many of their atoms as in the generated structure; the curves in the figure separate at large $n$ since the references contain more atoms).
The remaining differences are small: the generated structure has 0.05-0.08 fewer eight-membered rings per atom (10-14\%), while the numbers of rings of all other sizes agree within about 0.03; its MACE energy is 36~meV/atom higher, and 0.25\% of its atoms have coordination defects, i.e., fewer than 4 or more than 6 neighbors for Al, or fewer than 2 or more than 4 for O (0.05-0.15\% in the references).
Deviations in the rings and energies were also reported for diffusion models, e.g., a slight overestimate of the number of six-membered rings in silica~\cite{yang_generative_2025}, and higher energies than in the training data for slowly cooled silicon with standard denoising~\cite{finkler_inverse_2026}.

To generate alumina with a density gradient, we need a target at every density, while the available references are six cells of 120 atoms with densities from 2.28 to 3.49~g/cm$^3$, and the two references of Fig.~\ref{fig:homogeneous_alumina_reconstruction} at 2.92~g/cm$^3$.
To obtain targets from such limited data, we use two methods [Fig.~\ref{fig:space_dependent_alumina_visualization}(a)]: (i) supersampling, where snapshots of a short MD simulation of a 120-atom cell are quenched to nearby minima of the potential, which gives more environments without a larger cell; (ii) density interpolation, where we mix the environments of a cell with a lower and a cell with a higher density, since the local densities of their environments overlap.
In all our tests, the descriptors of such a mixture have a lower MMD$^2$ to a left-out reference than those of either cell (see Methods Sec.~\ref{sec:methods_graded}).

We discretize a continuous density profile, from 2.3 to 3.5~g/cm$^3$ along 70~\AA, into seven slabs, each with its own target distributions [Fig.~\ref{fig:space_dependent_alumina_visualization}(b)].
The density is prescribed by the initial number of atoms in each slab, and LE-RMC generates the corresponding local environments; atoms can move between the slabs, and the environments at a boundary contain atoms from both sides, hence no explicit model of the interfaces is needed.
The density of the final structure visibly follows the prescribed gradient: it increases from 2.4 to 3.3~g/cm$^3$ (averages over the slabs), within about 0.1~g/cm$^3$ of the target in all slabs except the densest one (0.2~g/cm$^3$ lower), and with local fluctuations it ranges from 2.3 to 3.5~g/cm$^3$ (averaged over 5~\AA).
Its slope is 96\% of that of the target at the end of the generation, and 72\% after the relaxation with MACE, during which atoms move from the denser to the lighter slabs.

The local environments change together with the density: in the five slabs with targets up to 3.1~g/cm$^3$, the average coordination numbers of Al and O agree with the references within 0.05, although in the lightest slab fewer Al atoms have four neighbors than in its reference.
The two densest slabs differ visibly from their references: their Al atoms have on average 0.2 and 0.3 fewer neighbors; the average of the densest slab (4.87) equals that of the reference at 3.3~g/cm$^3$, i.e., at its final density.
The distributions of the MACE site energies differ from the reference distributions by Wasserstein distances $W_1$ of 0.02-0.14~eV, compared to 0.04~eV in the homogeneous structure; the highest energies of O originate mainly from three O-O bonds of 1.50-1.59~\AA{} that are absent in the references (see SM Sec.~\ref{ssec:sm_interpolation}).
In total, 0.8\% of the atoms have coordination defects (0.25\% in the homogeneous structure).
A recent diffusion model can also generate layers of different oxides, each with its own density, but a gradual change of the density was not shown~\cite{jiang_equivariant_2026}.

Our procedure is not specific to density: given reference data, any property that changes the distribution of local environments, e.g., stoichiometry, can in principle be graded in the same way, which would allow one to build atomistic models of functionally graded materials without training a generator, and without simulating the process that creates the gradient.

\subsection{Evolution of the distribution of local environments with temperature}
\label{sec:temperature}

\begin{figure*}[htb]
  \centering
  \includegraphics[width=\textwidth]{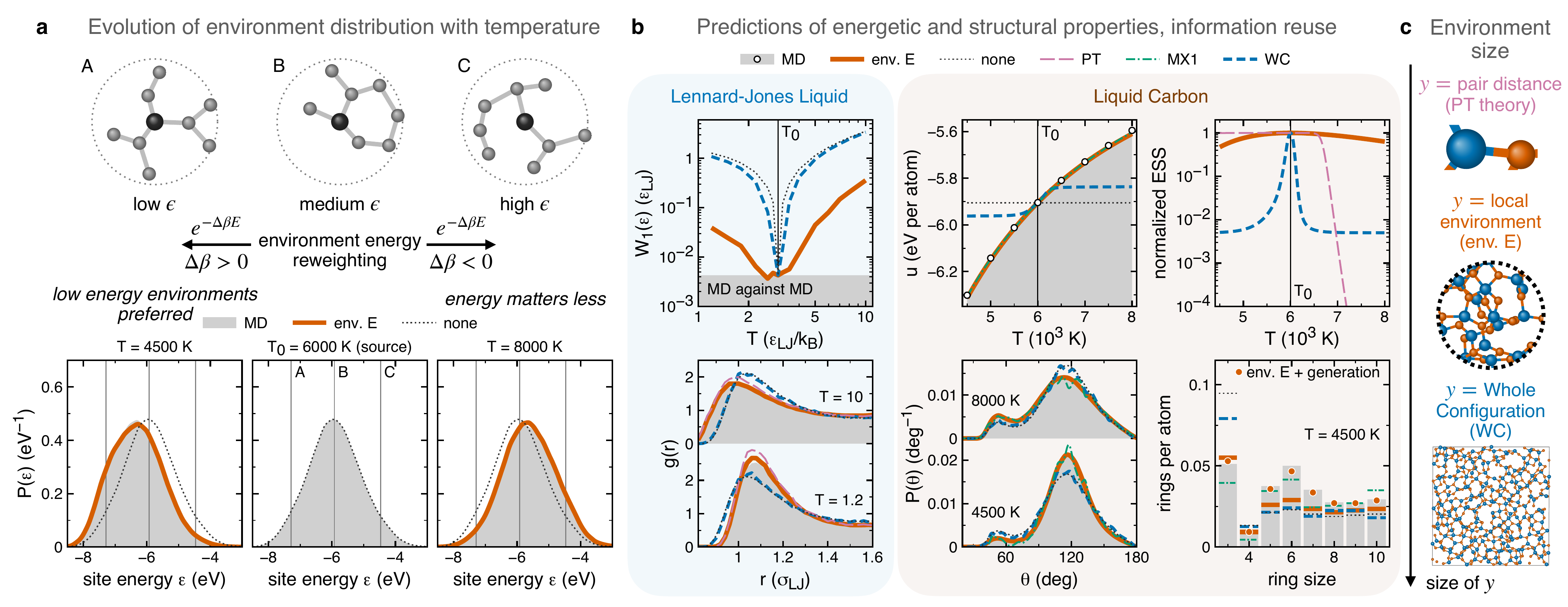}
  \caption{\label{fig:thermodynamic_figure}%
    Prediction of the evolution of liquids with temperature from their local environments.
    In all panels, MD is the upper edge of the gray area (and the open circles), environment-energy reweighting (env.~E, this work) is solid orange, and the source without reweighting (none) is dotted; the source temperature $T_0$ is $3\,\epsilon_{\rm LJ}/k_B$ for the LJ liquid and 6000~K for liquid carbon.
    Panel \textbf{a}: (top) environments of liquid carbon with low (A), medium (B) and high (C) site energies $\epsilon$, where only the atoms within 2.8~\AA\ are shown; when the inverse temperature changes by $\Delta \beta$, which is positive on cooling, the probability of an environment is reweighted by $e^{-\Delta \beta E}$, where $E$ is the environment energy of Eq.~(\ref{eq:environment_reweighting}), which is different from the site energy; (bottom) site-energy distributions $P(\epsilon)$ at 4500, 6000 (source) and 8000~K, where the vertical lines mark the site energies of A, B and C.
    Panel \textbf{b}: predictions compared with reweighting of whole configurations (WC, one-shot MBAR~\cite{shirts_statistically_2008}, dashed blue), pair distances (PT~\cite{piskulich_temperature_2020,saw_structure_2021}, long-dashed pink), and, for carbon, with the first-order extrapolation of averages (MX1~\cite{monroe_extrapolation_2020}, dash-dotted green).
    LJ liquid, averaged over five source simulations: (top) Wasserstein distance $W_1$ between the predicted and MD site-energy distributions, where the upper edge of the gray area (MD against MD) is the average distance between two simulations at $T_0$; (bottom) first peak of the RDF $g(r)$ at $T = 1.2$ and $10\,\epsilon_{\rm LJ}/k_B$, offset vertically.
    Liquid carbon: (top left) potential energy per atom $u$; (top right) normalized effective sample size (ESS)~\cite{grenioux_boltzmann_2026}, i.e., the effective fraction of the source samples (environments for env.~E, configurations for WC, and pairs for PT) used in the prediction [Eq.~(\ref{eq:normalized_ess})], where the decrease for PT is caused by only 9 pairs at short distances; (bottom left) distributions of the bond angles $\theta$ at 4500 and 8000~K, offset vertically; (bottom right) number of rings per atom at 4500~K, predicted directly from the source (horizontal lines), or calculated from structures generated with the site energies predicted by env.~E as the target (env.~E + generation, filled circles), compared with MD (gray bars).
    Panel \textbf{c}: variables $y$ of increasing size, whose distributions are reweighted by the different methods: pair distances (PT), local environments (env.~E) and whole configurations (WC).
    Numerical details are in Methods Secs.~\ref{sec:methods_liquids} to \ref{sec:methods_sampling}.
  }
\end{figure*}

Since a material can be represented by its distribution of local environments, we propose to describe a process by how it changes this distribution, and to generate coordinates only when they are needed.
Here, we show that its change with temperature can be predicted with statistical mechanics from a simulation at a single temperature (the source).
We test this on two equilibrium liquids, the Lennard-Jones (LJ) liquid and liquid carbon, whose average site energy in MD simulations changes from $-5.90$~eV at 6000~K (source) to $-6.30$~eV at 4500~K and $-5.60$~eV at 8000~K [Fig.~\ref{fig:thermodynamic_figure}(a)].

As noted in Sec.~\ref{sec:henderson_section}, the probability of an environment is not simply proportional to $e^{-\beta \epsilon}$. There are two reasons: (i) some environments can be formed by more arrangements of atoms than others, and (ii) neighboring environments share atoms, i.e., the environment of one atom restricts the possible environments of its neighbors, and therefore also their energies.
The number of arrangements does not depend on temperature; hence, if the environments in these one-component liquids were independent, the change of their probabilities with temperature would follow from their site energies alone.
Since they share atoms, it follows instead from the total energy $U$: cooling favors configurations with low $U$, and therefore an environment becomes more probable if the configurations in which a given atom has this environment have, on average, a lower $U$ than the entire ensemble.
We describe the local environment of an atom by $y = (\epsilon, \bm{q})$; when the inverse temperature changes from $\beta_0 = 1/(k_B T_0)$ to $\beta = \beta_0 + \Delta \beta$, its probability becomes, with the exponent to first order in $\Delta \beta$ (see Methods Sec.~\ref{sec:lae_thermodynamic_energy} for the derivation),
\begin{equation} \label{eq:environment_reweighting}
  P_{\beta}(y) = \frac{P_{\beta_0}(y) \, e^{-\Delta \beta E(y)}}{\sum_{y'} P_{\beta_0}(y') \, e^{-\Delta \beta E(y')}} ,
\end{equation}
i.e., each environment sampled at $\beta_0$ is assigned the weight $e^{-\Delta \beta E(y)}$, where the environment energy $E(y) = \langle U \rangle_{y} - \langle U \rangle$ is the average total energy of the configurations in which a given atom has the environment $y$, relative to the average over all configurations, both at $\beta_0$.
$E(y)$ consists of the site energy of the atom itself, relative to the average, and of the change of the energies of all other atoms, which contains the effect of the shared atoms.
We calculate $E(y)$ from the energy and the number of atoms in a region around this atom, and treat the rest of the system as a bulk liquid; to reduce the noise, we fit $E(y)$ with a single linear regression over all environments, and keep only the first order in $\Delta \beta$, since the second order can greatly increase the uncertainty~\cite{monroe_extrapolation_2020}.
We call this method environment-energy reweighting (env.~E).
For example, in liquid carbon, atoms with four neighbors have a site energy 0.35~eV below the average, but their $E(y)$ is 0.39~eV above the average, i.e., the energy of the other atoms is in total 0.74~eV higher: on cooling to 4500~K, their fraction decreases from 0.106 to 0.081 in MD and to 0.082 with env.~E, while the site energy alone predicts an increase to 0.127 (see SM Fig.~\ref{fig:thermodynamic_si6}).
Env.~E predicts the site-energy distributions at 4500 and 8000~K with an error (Wasserstein distance $W_1$) of 0.02~eV, compared to 0.04~eV when $E(y)$ is replaced by the site energy, and 0.3-0.4~eV without reweighting [Fig.~\ref{fig:thermodynamic_figure}(a) and SM Fig.~\ref{fig:thermodynamic_si2}].

The importance of local environments has been recognized before: Iwashita and Egami~\cite{iwashita_local_2014} interpreted the probabilities of coordination numbers in a metallic liquid as local free energies, obtained separately at each temperature, and Ronceray and Harrowell~\cite{ronceray_free_2016} derived how the overlap of neighboring environments determines the change of their probabilities with temperature, for a spin model on a lattice, starting from infinite temperature, where all overlaps can be enumerated.
Env.~E extends this idea to continuous arrangements of atoms with a realistic interatomic potential, where the correlations between environments are sampled by a simulation at a finite temperature.

Equation~(\ref{eq:environment_reweighting}) is not specific to local environments: for any variable $y$, the change of its distribution with temperature depends on how $y$ is related to the total energy~\cite{piskulich_temperature_2020,mahynski_predicting_2018,monroe_extrapolation_2020}, i.e., to first order, on $E(y)$.
The choice of $y$ is a trade-off between information and sampling [Fig.~\ref{fig:thermodynamic_figure}(c)].
For whole configurations (WC, one-shot MBAR~\cite{shirts_statistically_2008}) the equation is exact, but the typical configurations at two temperatures overlap less with increasing number of atoms~\cite{monroe_extrapolation_2020}: for liquid carbon at 4500 and 8000~K, WC effectively uses only one of the 200 source configurations [normalized effective sample size (ESS) in Fig.~\ref{fig:thermodynamic_figure}(b)]. This configuration is not typical of the target temperature; hence, the predictions of WC usually stay close to those without reweighting.
Pair distances, used in the theory of Piskulich and Thompson (PT)~\cite{piskulich_temperature_2020,saw_structure_2021}, are at the other limit, and contain no direct information on angles.
Local environments are in the intermediate regime: they describe the short-range order, the spread of $E(y)$ does not grow with the number of atoms, and every atom provides a sample; hence, for the same predictions, env.~E effectively uses 47\% and 63\% of the source environments (see Methods Sec.~\ref{sec:methods_sampling}; the ESS does not measure accuracy).

Figure~\ref{fig:thermodynamic_figure}(b) compares the predictions of these methods with MD.
For the LJ liquid at a fixed density of $0.8\,\sigma_{\rm LJ}^{-3}$, we choose the source temperature $T_0 = 3\,\epsilon_{\rm LJ}/k_B$, near which the value of the RDF at $r = 1\,\sigma_{\rm LJ}$ has a maximum as a function of temperature; for this source, PT was found to fail when the temperature change is large~\cite{saw_structure_2021}.
PT cannot describe this maximum, since in this theory the logarithm of the RDF is linear in $\beta$ at each distance; with env.~E, the RDF is a normalized average over environments with different $E(y)$, and its logarithm does not have to be linear.
Compared to PT, env.~E lowers the error of the RDF (see Methods Sec.~\ref{sec:methods_liquids}) by 64\% on heating to $T = 10\,\epsilon_{\rm LJ}/k_B$, and by 60\% on cooling to $T = 1.2\,\epsilon_{\rm LJ}/k_B$, where it slightly overestimates the height of the first peak (2.67, compared to 2.53 in MD, and 2.91 with PT).
At all 14 target temperatures in this range, the error of the RDF is lower than with PT, and the $W_1$ of the site energies is 10 to 80 times lower than without reweighting.

For liquid carbon at a fixed density of 2.0~g/cm$^3$, env.~E predicts the potential energy between 4500 and 8000~K within 0.015~eV per atom, with an accuracy comparable to that of the first-order extrapolation of averages (MX1)~\cite{monroe_extrapolation_2020} applied to the energy itself.
The bond angles predicted by env.~E closely follow those obtained with MD at 4500 and 8000~K, while those of MX1 are noisy.
In addition, MX1 has to be applied to every property separately, while env.~E predicts all properties of local environments with one set of weights, including the fractions of atoms with two, three and four neighbors (within 0.01 of MD) and the RDF (errors 7-8 times lower than without reweighting at 4500 and 8000~K, see SM Sec.~\ref{ssec:supplementary_data_thermo}).

Coordinates are needed for properties that are not determined by the descriptor of a single environment, e.g., larger rings.
Weighting the rings around each source atom with env.~E predicts 91-93\% of the change between 6000 and 4500~K for three- and four-membered rings, but only 21-41\% for rings with five to ten atoms [Fig.~\ref{fig:thermodynamic_figure}(b)]; the predictions of MX1 from the same source configurations are noisy, with standard errors of 20-120\% of the change.
For a more accurate prediction, we generate the liquid at 4500~K with LE-RMC, using the site energies of the potential of our MD simulations~\cite{fan_combining_2024}, with their distribution predicted by env.~E as the target.
We use only the energy term of the loss, which is sufficient, since the theorem also applies when the descriptor is the site energy of a given potential.
With $\tau = k_B T / N$, LE-RMC samples the Boltzmann distribution of the potential at 4500~K, with a penalty for site energies below the target [see Methods Eq.~(\ref{eq:methods_energy_penalty})]; hence, both the predicted distribution and the potential enter, and we do not separate their contributions.
The generated structures reproduce 88-100\% of the change for every ring size.

Within one phase and at a fixed density, the evolution of both liquids with temperature can thus be largely predicted from the fluctuations of their local environments at a single temperature.
In future work, environments that are absent from the source, e.g., those of another phase, could be included by combining several source simulations.
For other processes, e.g., quenching or irradiation, the change of the distribution could be learned, e.g., with methods that combine data with the known part of the physics~\cite{karniadakis_physics-informed_2021}, or measured; e.g., the increase of the disorder of local environments in irradiated graphite could be estimated from its thermal conductivity~\cite{iwanowski_bond-network_2025}.

\section{Discussion}

We have shown how to generate atomic structures by prescribing the distributions of local environments.
We have proven that in equilibrium the distribution of atom-centred descriptors uniquely determines the Boltzmann ensemble of any potential whose site energies are functions of these descriptors (atom-centred Henderson theorem), and that this ensemble has the maximum entropy among all ensembles with the same descriptor distribution.
For solids that are not in equilibrium, the same target is a modeling choice, which our results for homogeneous alumina support: the structure generated with local-environment reverse Monte Carlo (LE-RMC) and relaxed with MACE also reproduces the radial distribution functions and rings beyond the cutoff of the descriptor.
We then varied the target across space, density and temperature: we have generated functionally graded alumina over 7~nm, with targets obtained mostly from cells with 120 atoms and interpolated with density, and predicted the evolution of two liquids with temperature from simulations at a single temperature.

We note that the established approaches used to generate disordered structures often either simulate the process that creates them, e.g., oxidation~\cite{cyster_simulating_2021}, on timescales that are orders of magnitude shorter than those in experiments~\cite{cyster_simulating_2021,yang_generative_2025}, or prescribe low-dimensional statistics, e.g., pair correlation functions~\cite{mcgreevy_reverse_1988} or spectra~\cite{kwon_spectroscopy-guided_2024}, which constrain the local structure only partially.
By prescribing the full distribution of many-body environments in each region, we make its local structure an input to atomistic modeling. We can change these distributions without training a generator.
Our approach requires reference environments and a potential that provides the site energies and relaxes the generated solids.

Possible follow-ups are an implementation of LE-RMC on GPUs, since moves of distant atoms can in principle be evaluated in parallel (see Methods Sec.~\ref{sec:material_distance}), and the integration of our target with existing accurate and fast diffusion models~\cite{yang_generative_2025}.
Learned generators are complementary to our approach, since the target does not depend on the sampler: a generator has already been trained to match the local environments of a fixed set of references~\cite{kovacs_logan_2024}, and a diffusion model could be trained with the distributions of local environments as its condition, or steered towards them, as was shown, e.g., for the distribution of a distance in a protein~\cite{howard_mean-field_2026}.
This would combine an explicit many-body target with the speed of a learned generator, and the structures generated with LE-RMC could extend its training data.

Overall, we have proposed to describe solids and liquids by the distributions of their local environments, and to generate the positions of their atoms only when they are needed.
Process-structure relationships can then be divided into two steps: determining how a process changes these distributions (process-environment relationship) and generating structures that match them.
For the cooling of liquid carbon, we have shown both steps: statistical mechanics predicts the distributions, which directly give, e.g., the potential energy and the bond angles, while larger rings, which are not determined by a single environment, are predicted more accurately from the generated structures.
Since every atom provides a sample, few or small simulations can be sufficient for the first step, and its result can be imposed on larger structures, as we have shown for density-graded alumina; we are optimistic that this is also possible for other processes, e.g., annealing or irradiation, where the change of the distributions could be learned or measured.
This approach may be especially relevant for (i) understanding the amorphous alumina barriers of superconducting qubits, where a spatial variation of the coordination of Al is considered a potential source of decoherence~\cite{pappas_alternating-bias_2024}, (ii) modeling the solid-electrolyte interphases of lithium metal batteries, which are about 10-20~nm thick and often amorphous, and whose swelling in the electrolyte is correlated with the battery performance~\cite{zhang_capturing_2022}, and (iii) optimizing the gradients of functionally graded materials before their experimental synthesis.

\section*{Acknowledgments}

The Supplementary Material, to which we refer as SM, will be added in a future version of this preprint.

Claude Code \protect\bibfootnote{claude_code}{\url{https://claude.com/product/claude-code}} was used as an assistant for coding and editing of the manuscript.

\newpage

\begin{center}
\textbf{\large Methods}
\end{center}

\setcounter{equation}{0}
\setcounter{figure}{0}
\setcounter{table}{0}
\makeatletter
\renewcommand{\thefigure}{A\arabic{figure}}

\appendix
\def\@sectioncntformat#1{\csname the#1\endcsname.\quad}
\def\@hangfrom@section#1#2#3{\@hangfrom{#1#2}#3}
\makeatother

\section{Evaluation of the generative methods}
\label{sec:methods_evaluation}

Here, we explain the evaluations in Fig.~\ref{fig:generative_classification}, which concern only the target, i.e., what the user prescribes.
A physical potential is part of the target, while for a steered generator the target is only what the user adds during generation; such a generator also samples a well-defined ensemble, but its network provides the information that the target leaves open.

A target is general if it can contain many-body information on the arrangement of atoms. Few-body statistics (RMC, SGS, and GLASS, which can also be steered by spectra) are partially general, as are averages and labels (steered generators): a label can be any quantity known for the training structures, but it is usually a single number, e.g., the composition, which contains no many-body information, or the average ring size~\cite{finkler_inverse_2026,hu_graph_2026}, which contains it in part, as spectra do. Equivariant diffusion was developed for finite molecules.

A target is partially sufficient if it differentiates between the ensembles of a smaller class of potentials: (i) pair potentials, if the target contains all pair distribution functions up to the range of the potential (RMC, SGS, GLASS); (ii) a given potential plus pair terms, if the target contains all pair distribution functions up to the range of these terms (hybrid RMC, FEAR); (iii) a given potential plus terms proportional to the steered quantities, if the target is their averages (ATLAS); (iv) site energies that are linear in the descriptors and their squares, for the mean and variance matched by GRS (see SM Sec.~\ref{ssec:sm_linear_features}).
We evaluate our target for a descriptor that determines the site energies; the approximations of the descriptor used for alumina are listed in Sec.~\ref{sec:methods_alumina}.
Without a given potential, many ensembles can share the same averages or labels (Kwon 2024, Jiang 2026, de Lambilly 2026, MOSAIC); Kwon 2024 and de Lambilly 2026 are evaluated for the targets that they show, X-ray absorption spectra and averages, but they also name the pair distribution function~\cite{kwon_spectroscopy-guided_2024} and the distribution of the numbers of neighbors~\cite{lambilly_finetuning-free_2026} as possible targets.
Both similarities that SiMGen uses, to generate molecules and to guide another generator, compare the generated environments only with the reference, and not with each other [the GG term in Eq.~(\ref{eq:methods_mmd})]; therefore, they are in general not maximized when the two distributions are equal, while the MMD$^2$ is then minimized.

A target is partially tunable if it can be changed only through the conditions of a simulation, e.g., the temperature or quench rate, or through the conditions and labels used in training.
It is partially local if only pores, templates, the initial structure of a region~\cite{bernstein_amorphous-crystal_1998}, or an outer shape can be prescribed, and not the environments in each region.

\section{Proof of atom-centred Henderson theorem}
\label{sec:proof_henderson_uniqueness}

We consider $N$ atoms of fixed composition in a given periodic cell at inverse temperature $\beta = 1/(k_B T)$, and two site-energy potentials $U^{(\alpha)}(\bm{x}) = \sum_{i} \epsilon^{(\alpha)}(\bm{q}_i(\bm{x}))$ with $\alpha = 1, 2$ [Eq.~(\ref{eq:site_energy_ensemble})], defined on the same descriptor $\bm{q}$, which includes the species of the central atom and of its neighbors.
We denote their Boltzmann distributions with $p^{(\alpha)}_{\beta}$, the partition functions with $Z^{(\alpha)}_{\beta}$, the averages over $p^{(\alpha)}_{\beta}$ with $\langle \cdot \rangle^{(\alpha)}_{\beta}$, and the descriptor distributions of Eq.~(\ref{eq:descriptor_distribution}), i.e., the one-atom marginals of the descriptor, with $P^{(\alpha)}_{\beta}(\bm{q})$.
We assume that each site energy is bounded from below, $\epsilon^{(\alpha)} \geq -b$, for every descriptor that an arrangement of the atoms can have.
The site energies can be infinite to describe hard cores, as long as the configurations with finite energy, which form the support of $p^{(\alpha)}_{\beta}$, have a nonzero volume; hence $0 < Z^{(\alpha)}_{\beta} < \infty$.

As in Eq.~(\ref{eq:energy_from_descriptors}), the average of either potential in either ensemble depends on the distribution of configurations only through the marginal,
\begin{equation} \label{eq:methods_marginal_identity}
  \langle U^{(\gamma)} \rangle^{(\alpha)}_{\beta} = N \int d\bm{q} \, P^{(\alpha)}_{\beta}(\bm{q}) \, \epsilon^{(\gamma)}(\bm{q}) , \quad \alpha, \gamma = 1, 2 ;
\end{equation}
we call this the marginal identity, and it is the only property of site-energy potentials that the proof uses.
To distinguish the two distributions, we use the Jeffreys divergence $J(p^{(1)}_{\beta}, p^{(2)}_{\beta})$, the sum of the two Kullback-Leibler divergences, $D(p \| p') = \int d\bm{x} \, p(\bm{x}) \ln \left[ p(\bm{x}) / p'(\bm{x}) \right]$, which are nonnegative and vanish only for equal distributions, so that $J(p^{(1)}_{\beta}, p^{(2)}_{\beta}) = 0$ if and only if $p^{(1)}_{\beta} = p^{(2)}_{\beta}$ almost everywhere. When the four averages $\langle U^{(\gamma)} \rangle^{(\alpha)}_{\beta}$ are finite, each $D$ splits into an energy average and a partition-function term, the partition-function terms cancel in the sum, and the Jeffreys divergence contains only energy averages:
\begin{equation} \label{eq:methods_jeffreys_energies}
\begin{split}
  J(p^{(1)}_{\beta}, p^{(2)}_{\beta}) &= D(p^{(1)}_{\beta} \| p^{(2)}_{\beta}) + D(p^{(2)}_{\beta} \| p^{(1)}_{\beta}) \\
  &= \beta \big[ \langle U^{(2)} - U^{(1)} \rangle^{(1)}_{\beta} \\
  &\qquad - \langle U^{(2)} - U^{(1)} \rangle^{(2)}_{\beta} \big] ,
\end{split}
\end{equation}
and the marginal identity turns Eq.~(\ref{eq:methods_jeffreys_energies}) into Eq.~(\ref{eq:joint_marginal_divergence}).
If $P^{(1)}_{\beta}(\bm{q}) = P^{(2)}_{\beta}(\bm{q})$, the marginal identity gives each potential the same average in both ensembles, $\langle U^{(\gamma)} \rangle^{(1)}_{\beta} = \langle U^{(\gamma)} \rangle^{(2)}_{\beta}$; the average in its own ensemble is finite, since $U^{(\gamma)}$ is bounded below and the cell has a finite volume, and hence all four averages are finite and $J(p^{(1)}_{\beta}, p^{(2)}_{\beta}) = 0$.
Therefore $p^{(1)}_{\beta} = p^{(2)}_{\beta}$ almost everywhere, i.e., (i) the two supports coincide up to a set of zero volume, and (ii) $U^{(2)} - U^{(1)} = \beta^{-1} \ln (Z^{(1)}_{\beta} / Z^{(2)}_{\beta})$ almost everywhere on them; the converse follows trivially, since equal distributions have equal marginals.
Hence the two site energies can differ only by a gauge, a function $\eta = \epsilon^{(2)} - \epsilon^{(1)}$ (taken where both are finite) whose sum over the atoms is the same for almost every configuration in the support,
\begin{equation} \label{eq:methods_gauge}
  \sum_{i=1}^{N} \eta(\bm{q}_i(\bm{x})) = c ,
\end{equation}
with $c = \beta^{-1} \ln (Z^{(1)}_{\beta} / Z^{(2)}_{\beta})$; a constant shift of the site energy of each species is one such gauge.

The marginal identity also gives the maximum-entropy property. For any probability density $\tilde{p}$ with the marginal of $p^{(1)}_{\beta}$, it gives $\langle U^{(1)} \rangle_{\tilde{p}} = \langle U^{(1)} \rangle^{(1)}_{\beta}$, and inserting $\ln p^{(1)}_{\beta} = -\beta U^{(1)} - \ln Z^{(1)}_{\beta}$ into the Kullback-Leibler divergence gives
\begin{equation} \label{eq:methods_max_entropy}
\begin{split}
  D(\tilde{p} \| p^{(1)}_{\beta}) &= - H(\tilde{p}) + \beta \langle U^{(1)} \rangle_{\tilde{p}} + \ln Z^{(1)}_{\beta} \\
  &= H(p^{(1)}_{\beta}) - H(\tilde{p}) \geq 0 ,
\end{split}
\end{equation}
where $H(p) = -\int d\bm{x}\, p \ln p$ is the entropy, and the second equality uses $H(p^{(1)}_{\beta}) = \beta \langle U^{(1)} \rangle^{(1)}_{\beta} + \ln Z^{(1)}_{\beta}$. Hence, the Boltzmann distribution has the largest entropy among all distributions with its descriptor marginal, and, since Eq.~(\ref{eq:methods_max_entropy}) requires only equal average energies, also among all distributions with the same average energy.
This property is a case of the maximum-entropy principle~\cite{jaynes_information_1957,csiszar_i-divergence_1975}, where the quantities with prescribed averages are the numbers of atoms with each descriptor.
If the prescribed marginal is not that of a Boltzmann distribution, as may be the case for an amorphous solid, the distribution with the maximum entropy still exists and is unique, provided that at least one distribution with a finite entropy has this marginal~\cite{csiszar_i-divergence_1975}; in practice, we estimate the marginal from a finite number of structures, and match it within a finite loss.

The descriptor in the marginal can be finer than the one the site energies are written in: if $\bm{q}$ is a function of a descriptor $\bm{q}'$, both potentials are also site-energy potentials on $\bm{q}'$, and equal marginals $P(\bm{q}')$ identify the ensemble. In particular, the marginal of a descriptor that is complete at a cutoff $r_c$, i.e., that distinguishes any two environments within $r_c$ not related by a rotation, inversion or permutation of like atoms~\cite{nigam_completeness_2024}, identifies the Boltzmann ensemble of every potential whose site energies depend only on the atoms within $r_c$ and are invariant under these operations. In contrast, if the energy cannot be written, up to a constant, as a sum of site energies on a coarser descriptor $\bm{q}''$, the marginal $P(\bm{q}'')$ in general does not identify the ensemble: a potential on $\bm{q}''$ that reproduces $P(\bm{q}'')$ has a different Boltzmann distribution.
These statements hold within the class of site-energy potentials on the descriptor, for the exact marginals of the ensembles and a finite cell. SM Sec.~\ref{sec:sm_henderson_proofs} gives further details of the proof, the content of the gauge, and the case of site energies linear in features of the descriptor.

\section{Distance between materials}
\label{sec:material_distance}

For $N_G$ generated and $N_R$ reference environments with descriptors $\bm{q}^G_i$ and $\bm{q}^R_j$, we estimate the squared MMD as~\cite{gretton_kernel_2012}
\begin{equation} \label{eq:methods_mmd}
\begin{split}
  {\rm MMD}^2 &= \frac{1}{N_G^2} \sum_{i, j} k(\bm{q}^G_i, \bm{q}^G_j) - \frac{2}{N_G N_R} \sum_{i, j} k(\bm{q}^G_i, \bm{q}^R_j) \\
  & \quad + \frac{1}{N_R^2} \sum_{i, j} k(\bm{q}^R_i, \bm{q}^R_j) ,
\end{split}
\end{equation}
where the three terms are the similarities between the generated environments (GG), between the generated and reference environments (GR), and between the reference environments (RR), and $k(\bm{q}, \bm{q}') = \sum_{s} e^{- \| \bm{q} - \bm{q}' \|^2 / (2 \sigma_s^2)}$ is a sum of three Gaussian kernels with bandwidths $\sigma_s$.
For Gaussian kernels, and hence for their sum, the MMD is a metric on distributions, i.e., it is zero only if the two distributions are equal~\cite{gretton_kernel_2012}.
The bandwidths are one half, one and two times the median distance between the reference descriptors, calculated for all pairs of species together (homogeneous alumina), or for each pair of species separately (graded alumina, from the two references at 2.92~g/cm$^3$ and used for all slabs; see SM Sec.~\ref{ssec:combined_loss} for details).

The distance between the distributions of the site energies is
\begin{equation} \label{eq:methods_wasserstein}
  W_1 = \int d\epsilon \, \left| F_G(\epsilon) - F_R(\epsilon) \right| ,
\end{equation}
where $F_G$ and $F_R$ are the cumulative distribution functions of the generated and reference site energies; it is also a metric~\cite{panaretos_statistical_2019}, and in contrast to the MMD it does not depend on the choice of a kernel.
In the loss and its floors, we approximate this integral by the average difference between the sorted energies, $W_1 \approx \frac{1}{N_G} \sum_{i=1}^{N_G} | \epsilon^G_{(i)} - \epsilon^R_{(i)} |$; since the reference and the generated structure can have different numbers of atoms, we divide the sorted energies of the reference into $N_G$ parts of equal probability, and $\epsilon^R_{(i)}$ is the median of part $i$.

For materials with several species, $W_1$ is an average over the species weighted by their numbers of atoms, and the MMD$^2$ is a weighted sum over the pairs of species of the central and neighboring atoms, e.g., Al (center)-O (neighbors), O-Al, Al-Al and O-O for alumina,
\begin{equation} \label{eq:methods_pair_weights}
\begin{split}
  {\rm MMD}^2 &= \sum_{Z, Z'} \omega_{Z Z'} \, {\rm MMD}^2_{Z Z'} , \\
  \omega_{Z Z'} &= \frac{N_Z}{N} \, \frac{\bar{n}_{Z Z'} + 1}{\sum_{Z''} (\bar{n}_{Z Z''} + 1)} ,
\end{split}
\end{equation}
where ${\rm MMD}^2_{Z Z'}$ compares the descriptors of the atoms of species $Z$ calculated from their neighbors of species $Z'$, $N_Z / N$ is the fraction of atoms of species $Z$ in the reference, and $\bar{n}_{Z Z'}$ is the average number of these neighbors within the cutoff of the descriptor (see SM Sec.~\ref{ssec:combined_loss} for the values).
Each pair of species has its own distribution of descriptors, which is a modeling choice: the MMD$^2$ does not compare how the neighbors of different species are combined around the same atom.
$W_1$ is partially sensitive to it, since the site energy of the proxy is the sum of the contributions of both species.

The floors $\mathcal{L}^0_{\bm{q}}$ and $\mathcal{L}^0_{\epsilon}$ in Eq.~(\ref{eq:material_distance}) are the typical values of the two terms for a sample of the reference with as many atoms as the generated structure; a term close to 1 therefore means that the generated structure differs from the reference as much as such a sample does.
For homogeneous alumina, we take 40 cubic regions of the size of the generated cell at random positions in the two references, randomly select from each region as many Al and O environments as in the generated structure, and compare them with all environments of the two references (including the selected ones); the floor of each term is its median over the 40 regions.
For graded alumina, regions of the size of a slab cannot be cut from the small cells of 120 atoms, and we treat the environments as independent samples of the reference of each slab instead (Sec.~\ref{sec:methods_graded}); since the two definitions differ, values in units of the floors should not be compared between the two structures.
For liquid carbon, the loss is $W_1$ alone, in eV and not divided by a floor; we compare it instead with the average loss of the configurations of an MD simulation, and a lower loss is not always better (Sec.~\ref{sec:rmc_annealing}).

We use the MMD for the descriptors because of its convergence with the number of samples.
For $n$ independent samples from each distribution, the error of the estimated MMD decreases as~\cite{gretton_kernel_2012}
\begin{equation} \label{eq:methods_mmd_rate}
  \left| {\rm MMD}_{n} - {\rm MMD} \right| = O(n^{-1/2}) ,
\end{equation}
independently of the dimension $d$ of the descriptor, while the average Wasserstein distance between a distribution $P$ with a density in $d$ dimensions and its own $n$ samples, $P_n$, is bounded from below by~\cite{panaretos_statistical_2019}
\begin{equation} \label{eq:methods_wasserstein_rate}
  \langle W_1 [ P_n, P ] \rangle \geq C \max \left( n^{-1/2}, n^{-1/d} \right) ,
\end{equation}
where $C$ does not depend on $n$; the first term originates from the statistical fluctuations of a finite sample, and the second term from the distance between the samples, which decreases slowly with $n$ in high dimensions.
For descriptors with many independent components the second term is larger, and increasing the size of the reference would barely improve the estimate of the Wasserstein distance; for the one-dimensional site energies the Wasserstein distance converges as fast as the MMD, i.e., as $n^{-1/2}$, if the energies are bounded~\cite{panaretos_statistical_2019}.
We note that the environments of neighboring atoms are correlated and are not independent samples, hence the above rates were used as a guide for choosing the distance, and not to estimate its error.
We also note that the MMD$^2$ and the loss of Eq.~(\ref{eq:material_distance}) do not satisfy the triangle inequality in general, which is not required for the generation.

After a move of one atom, only the terms of the environments that contain this atom have to be recalculated, and the cost of a move is linear in $N_G + N_R$.
Moves of atoms whose environments do not overlap can in principle also be evaluated in parallel, with an error due to the coupling of all environments in the GG term and in $W_1$.

\section{Simulated annealing and choice of the fictitious temperature}
\label{sec:rmc_annealing}
In LE-RMC, we generally start from random atomic positions in which no two atoms are closer than a minimum distance.
This distance is chosen to be shorter than all interatomic distances in the reference, such that all reference configurations can be generated.
We propose random moves of one atom at a time, with displacements drawn from a normal distribution, and accept a move if it lowers the loss, or with probability $e^{-\Delta \mathcal{L} / \tau}$ if it raises the loss by $\Delta \mathcal{L}$~\cite{mcgreevy_reverse_2001}; moves that bring two atoms closer than the minimum distance are rejected.
As in simulated annealing~\cite{kirkpatrick_optimization_1983}, the fictitious temperature is gradually lowered; we lower it from $\tau_0$ to $\tau_{\rm end}$ geometrically with the index of the move $m = 0, \dots, M - 1$,
\begin{equation} \label{eq:methods_annealing}
  \tau_m = \tau_0 \left( \frac{\tau_{\rm end}}{\tau_0} \right)^{m / (M - 1)} ,
\end{equation}
where $M$ is the total number of moves.
To choose $\tau_0$, we calculate the change of the loss for 2500 trial moves of the initial structure, which are not applied, and take the median increase $\Delta \mathcal{L}_{\rm med}$ of those that raise it; with $\tau_0 = \Delta \mathcal{L}_{\rm med} / \ln 2$, half of these moves would be accepted with a probability of at least $1/2$.

For alumina, we use $w = 1$ in Eq.~(\ref{eq:material_distance}), a minimum distance of 1.6~\AA, displacements with a standard deviation (of each Cartesian component) decreasing from 0.20 to 0.05~\AA, and $\tau_{\rm end} / \tau_0 = 10^{-6}$ with 45 million moves for the homogeneous structure, or $10^{-4}$ with 10 million moves for the graded structure.

Once equilibrated at a fixed $\tau$, this procedure samples the distribution $\pi_{\tau}(\bm{x}) = e^{-\mathcal{L}(\bm{x}) / \tau} / Z_{\tau}$, defined on the configurations without pairs of atoms closer than the minimum distance.
As in Eq.~(\ref{eq:methods_max_entropy}), any distribution $\tilde{p}$ on these configurations with the same average loss has $D(\tilde{p} \| \pi_{\tau}) = H(\pi_{\tau}) - H(\tilde{p}) \geq 0$, i.e., $\pi_{\tau}$ has the maximum entropy at its average loss.
We note that sampling configurations with a fixed $P(\bm{q})$ would be difficult, since almost any move of an atom changes $P(\bm{q})$; the loss allows these changes at a cost.

To decide which $\tau$ to use, we compare $\pi_{\tau}$ with the distribution $p_R(\bm{x})$ of the configurations that the reference, in equilibrium or not, would have with the number of atoms and the cell of the generated structure.
The Kullback-Leibler divergence between them is
\begin{equation} \label{eq:methods_tau_choice}
  D(p_R \| \pi_{\tau}) = - H(p_R) + \frac{\langle \mathcal{L} \rangle_R}{\tau} + \ln Z_{\tau} ,
\end{equation}
where $\langle \cdot \rangle_R$ and $\langle \cdot \rangle_{\tau}$ are averages over $p_R$ and $\pi_{\tau}$.
Since $\partial \ln Z_{\tau} / \partial (1/\tau) = - \langle \mathcal{L} \rangle_{\tau}$, the derivative of $D(p_R \| \pi_{\tau})$ with respect to $1/\tau$ is $\langle \mathcal{L} \rangle_R - \langle \mathcal{L} \rangle_{\tau}$, and the second derivative is the variance of the loss in $\pi_{\tau}$, which is nonnegative; therefore, $D(p_R \| \pi_{\tau})$ is minimized at the matched $\tau$, denoted with $\tau^*$, at which the two average losses are equal.
Such a $\tau^*$ exists if the average loss of the reference is between the lowest loss and the average loss of random configurations.
For any other $\tau$, Eq.~(\ref{eq:methods_tau_choice}) with $\langle \mathcal{L} \rangle_R = \langle \mathcal{L} \rangle_{\tau^*}$ and $H(\pi_{\tau^*}) = \langle \mathcal{L} \rangle_{\tau^*} / \tau^* + \ln Z_{\tau^*}$ gives
\begin{equation} \label{eq:methods_tau_difference}
  D(p_R \| \pi_{\tau}) = D(p_R \| \pi_{\tau^*}) + D(\pi_{\tau^*} \| \pi_{\tau}) .
\end{equation}
The first term is the minimum, i.e., the difference from the reference that remains even at $\tau^*$; its value requires the entropy of the reference, which we do not know.
The second term is the price of using $\tau$ instead of $\tau^*$; it compares two generated distributions, and the reference enters only by fixing $\tau^*$ through its average loss.

For liquid carbon, we use the site energies of the potential of the MD simulations.
In Fig.~\ref{fig:algorithm_explanation}(e), the target consists of the site energies in the source simulation at 6000~K, and the average loss of the reference, 0.024~eV, is that of the configurations of a second, independent simulation (Sec.~\ref{sec:methods_liquids}).
We generate configurations at seven values of $\tau$ between 0.5 and $1.5 \, k_B T / N$ (the two highest are outside the range of the plot), with two simulations at each $\tau$, one started from a configuration of the source simulation, and one from random positions, with $\tau$ first lowered to its final value; we use a minimum distance of 0.90~\AA, displacements with a standard deviation of 0.2~\AA, and 9.5 million moves at the fixed $\tau$ (see SM Sec.~\ref{ssec:reweighting_numerics} for details).
At all our $\tau$ below $\tau^*$, the fraction of atoms with three neighbors agrees with MD within 0.4 percentage points, but the standard deviation of the total energy is at most 0.23 of that in MD.

For the rings at 4500~K in Fig.~\ref{fig:thermodynamic_figure}(b), the target consists of the site energies predicted by env.~E, and the average loss of the reference is not known in advance; we therefore use $\tau = k_B T / N$, which requires only the temperature and the number of atoms, with the same minimum distance and displacements.
With this choice, the total deviation of the site energies from the target enters as an energy in a Boltzmann factor,
\begin{equation} \label{eq:methods_energy_penalty}
\begin{split}
  \frac{\mathcal{L}}{\tau} &= \beta \sum_{i=1}^{N} \left| \epsilon^G_{(i)} - \epsilon^R_{(i)} \right| \\
  &= \beta \Big[ U(\bm{x}) + 2 \sum_{i=1}^{N} \max \big( 0, \epsilon^R_{(i)} - \epsilon^G_{(i)} \big) \Big] + {\rm const} ,
\end{split}
\end{equation}
where $\beta = 1 / (k_B T)$, and $\epsilon^G_{(i)}$ and $\epsilon^R_{(i)}$ are the site energies of the generated structure and of the target, sorted from the lowest to the highest; hence, LE-RMC samples the Boltzmann distribution of the potential, with a penalty for site energies below the target.
We test this choice at 6000~K, where $\tau^*$ is known from Fig.~\ref{fig:algorithm_explanation}(e): $k_B T / N$ is about 7\% higher than $\tau^*$, and the second term of Eq.~(\ref{eq:methods_tau_difference}), calculated by integrating $\langle \mathcal{L} \rangle_R - \langle \mathcal{L} \rangle_{\tau}$ over $1/\tau$, is only about 1.3~nats for a whole configuration of 2000 atoms, compared to about 45~nats at the lowest $\tau$.
At both 6000 and 4500~K, the average loss of the configurations generated with $\tau = k_B T / N$ is 1.5 times that of the MD configurations at the same temperature, where both losses are calculated with the target used in the generation; this is consistent with a similar quality of this choice at both temperatures.
The generated liquid still differs from MD: its energy is 0.03~eV per atom higher at both temperatures, as the penalty acts only on site energies below the target, and the standard deviation of its total energy at 6000~K is 0.51 of that in MD.
The numbers of rings are averaged over two simulations, one started from random positions (29 million moves at the fixed $\tau$) and one from a configuration of the source simulation at 6000~K (22 million moves), which agree within 4\% for every ring size; MD at 4500~K does not enter the generation, and is used only for comparison.

\section{Descriptor and proxy energies for alumina}
\label{sec:methods_alumina}
We describe the environment of atom $i$ with its species $Z_i$ and one vector for each species $Z$ of its neighbors, i.e., $\bm{q}_i = (Z_i, \bm{q}_i^{\rm Al}, \bm{q}_i^{\rm O})$.
To obtain each vector, we calculate the 494 ACE invariants $\bm{B}_i^{Z}$~\cite{drautz_atomic_2019}, with up to five-body terms, 13 radial functions and angular momenta up to $l = 4$, from the neighbors of species $Z$ within the cutoff (see SM Sec.~\ref{ssec:descriptor_dim_completeness} for the basis functions), and reduce their number with a random projection to make the kernels faster to evaluate,
\begin{equation} \label{eq:methods_projection}
  \bm{q}_i^{Z} = \bm{W} \bm{B}_i^{Z} , \quad \bm{W} \bm{W}^{T} = \bm{1} ,
\end{equation}
where $\bm{W}$ is a matrix with 54 orthonormal rows, equal for all pairs of species.
The arrangement of $N_{\rm n} \geq 3$ neighbors of one species around the central atom has $3 N_{\rm n} - 3$ degrees of freedom after removing the rotations; 54 components can therefore describe up to 19 neighbors, more than in any of our references.
We verified that the Jacobian of $\bm{q}_i^{Z}$ with respect to the positions of the neighbors has the maximum rank, equal to the number of these degrees of freedom, for all environments in the disordered training structures of the proxy, i.e., the descriptor distinguishes an arrangement of the neighbors of species $Z$ from all nearby arrangements not related to it by a rotation~\cite{pozdnyakov_local_2021} (see SM Sec.~\ref{ssec:w_matrix}).
In crystalline corundum the rank is lower, as for any smooth invariant descriptor in symmetric environments~\cite{pozdnyakov_local_2021}.
The rank is a local property, and it does not prove completeness, although in practice single environments can often be reconstructed from descriptors with a few tens of components~\cite{nigam_reconstructing_2026}.
Moreover, since the neighbors of the two species are described separately, their relative orientation is not resolved; this is a limit of the chosen descriptor and not of the method, which can in principle use a joint descriptor of all neighbors.

The site energy of the ACE proxy is linear in the descriptor,
\begin{equation} \label{eq:methods_proxy}
  \epsilon_i = b_{Z_i} + \sum_{Z} \bm{c}_{Z_i Z} \cdot \bm{q}_i^{Z} ,
\end{equation}
where the coefficients $b_{Z_i}$ and $\bm{c}_{Z_i Z}$ were fitted with least squares to the site energies of MACE in 44 training structures: the two references at 2.92~g/cm$^3$ and their copies with small random displacements, cells with 120 atoms, corundum, and structures from earlier generation runs (see SM Sec.~\ref{ssec:wasserstein_distance}); in the loss, we use the proxy for both the generated and the reference structures.
The root-mean-square error of the proxy is 0.14~eV for Al and 0.17~eV for O in these two references and their copies, and 0.44 and 0.53~eV in six other structures from the same generation runs, which were not used in the fit.
The principal components in Figs.~\ref{fig:algorithm_explanation}(a) and \ref{fig:homogeneous_alumina_reconstruction}(a) are calculated from the descriptors $\bm{q}_i^{\rm O}$ of all Al atoms in the training structures of the proxy; the first two contain 51\% and 19\% of their variance (see SM Sec.~\ref{ssec:sm_alumina_references} for details).
As the proxy is a sum over the species of the neighbors, its average energy depends only on the separate distributions $P_{Z Z'}$ of the descriptors $\bm{q}_i^{Z'}$ of the atoms of species $Z$,
\begin{equation} \label{eq:methods_pair_sufficiency}
  \langle U \rangle = \sum_{Z} N_Z \Big[ b_Z + \sum_{Z'} \int d\bm{q} \, P_{Z Z'}(\bm{q}) \, \bm{c}_{Z Z'} \cdot \bm{q} \Big] .
\end{equation}
For two potentials of this form, this equation replaces the marginal identity in the proof of Sec.~\ref{sec:proof_henderson_uniqueness}; hence, in equilibrium, equal distributions $P_{Z Z'}$ for all pairs of species imply equal Boltzmann ensembles.
The MMD$^2$ of Eq.~(\ref{eq:methods_pair_weights}) compares exactly these distributions, and since all its weights are positive, it is zero only if all of them are equal.
The approximations with respect to MACE are: (i) the cutoff of 3.6~\AA, while the site energies of MACE depend on atoms up to 9~\AA{} away; (ii) the separate description of the neighbors of different species; (iii) the linear form of the proxy.

The generated structures are relaxed with MACE at a constant cell (L-BFGS algorithm, until all forces are below $10^{-6}$~eV/\AA), which leaves a small residual pressure ($-0.3$~GPa for the homogeneous and 0.6~GPa for the graded structure).
For the rings and the BNE, we consider two atoms of any species as bonded if they are closer than 2.35~\AA, as for the coordination numbers.
For the comparison of the BNE in Sec.~\ref{sec:generation}, we randomly select as many atoms from each reference as in the generated structure, calculate the BNE of their local bond networks, and average over 50 selections.

\section{Targets for density-graded alumina}
\label{sec:methods_graded}
All reference structures of alumina are from Ref.~\cite{harper_vibrational_2024}.
To increase the number of reference environments of a small cell (supersampling), we run a short MD simulation of this cell with MACE at a constant volume, and quench snapshots taken at regular intervals to the nearby minima of the potential in the same cell; the target contains the environments of all quenched structures.
We simulate at 1500~K with a Langevin thermostat and a time step of 2~fs, and after 500~fs of equilibration quench 20 snapshots taken every 100~fs, which lead to 9 to 16 distinct structures, depending on the cell; a structure obtained from several snapshots is counted several times.
We assume that the distributions of local environments do not depend on the size of the cell; for alumina, the coordination numbers and RDFs were found to be nearly independent of it between 120 and 7680 atoms at a density of about 2.9~g/cm$^3$~\cite{harper_vibrational_2024}.

For a density $\rho$ without a reference, we interpolate linearly between the distributions of the references with a lower and a higher density, $\rho_1 < \rho < \rho_2$,
\begin{equation} \label{eq:methods_interpolation}
  P_{\rho} = (1 - \lambda) P_{\rho_1} + \lambda P_{\rho_2} , \quad \lambda = \frac{\rho - \rho_1}{\rho_2 - \rho_1} ,
\end{equation}
where $P$ is the distribution of the descriptors or of the site energies.
In practice, we mix whole quenched structures of the two references in the proportion closest to $(1 - \lambda) : \lambda$, with 20 structures in total.
We tested the interpolation by leaving out one reference and mixing a lighter and a denser cell with 120 atoms, in all 28 possible combinations.
The mixture is always closer to the reference than both cells, as measured by the MMD$^2$ of the descriptors and by the $W_1$ of the local densities, i.e., the mass of all atoms within 3.6~\AA{} of an atom, including the atom itself, divided by the volume of this sphere; for the $W_1$ of the coordination numbers and of the site energies (of MACE and of the proxy) it is not systematically closer (see SM Sec.~\ref{ssec:sm_interpolation} for details).

\begin{table}[b]
\caption{\label{tab:methods_slabs}%
References of the seven slabs of density-graded alumina: target density of the slab, densities of the cells of its reference (all in g/cm$^3$), and number of structures used of each cell (quenched structures of cells with 120 atoms, except for the slab at 2.9~g/cm$^3$).}
\begin{ruledtabular}
\begin{tabular}{lll}
Slab & Cells & Structures \\
\hline
2.3 & 2.28 & 20 \\
2.5 & 2.28 and 2.88 & 13 and 7 \\
2.7 & 2.28 and 2.88 & 6 and 14 \\
2.9 & 2.92 (3240 and 7680 atoms) & 2 \\
3.1 & 2.98 and 3.17 & 7 and 13 \\
3.3 & 3.30 & 20 \\
3.5 & 3.49 & 20 \\
\end{tabular}
\end{ruledtabular}
\end{table}

To generate a structure with a density gradient, we divide a cell of $18 \times 18 \times 70$~\AA$^3$ with 1945 atoms into seven slabs of 10~\AA{} along $z$, whose references are given in Table~\ref{tab:methods_slabs}.
The loss is the sum over the slabs, $\mathcal{L} = \sum_{\nu} \mathcal{L}_{\nu}$, with
\begin{equation} \label{eq:methods_graded_loss}
  \mathcal{L}_{\nu} = \frac{N_{\nu}}{N_{\nu}^{\rm init}} \frac{{\rm MMD}^2_{\nu}}{\mathcal{L}^0_{\bm{q}, \nu}} + w \frac{W_{1, \nu}}{\mathcal{L}^0_{\epsilon, \nu}} ,
\end{equation}
where ${\rm MMD}^2_{\nu}$ and $W_{1, \nu}$ compare the environments of the atoms in slab $\nu$ with the reference of this slab, $\mathcal{L}^0_{\bm{q}, \nu}$ and $\mathcal{L}^0_{\epsilon, \nu}$ are their floors, and $N_{\nu}$ and $N_{\nu}^{\rm init}$ are the current and the initial number of atoms in the slab.
The initial number of atoms is given by the density of the reference of the slab, with the stoichiometry of Al$_2$O$_3$.
An atom belongs to the slab in which it is currently located, hence it can move to another slab during the generation, and its environment includes its neighbors in the adjacent slabs.

The floor of the MMD$^2$ can be calculated without sampling.
For $N_{\nu}$ generated and $N_{R, \nu}$ reference environments drawn independently from the same distribution, the average of Eq.~(\ref{eq:methods_mmd}) is
\begin{equation} \label{eq:methods_mmd_floor}
  \langle {\rm MMD}^2 \rangle = \left[ k(\bm{q}, \bm{q}) - \langle k \rangle \right] \left( \frac{1}{N_{\nu}} + \frac{1}{N_{R, \nu}} \right) ,
\end{equation}
since $N_{\nu}$ of the $N_{\nu}^2$ terms in GG, and $N_{R, \nu}$ of the $N_{R, \nu}^2$ terms in RR, are the similarity of an environment to itself, $k(\bm{q}, \bm{q})$, while all other terms, including those in GR, are on average $\langle k \rangle$, the average similarity of two independent environments.
We use this average for the initial number of atoms as the floor $\mathcal{L}^0_{\bm{q}, \nu}$, where the four pairs of species, each with its own number of descriptors (e.g., the number of Al atoms for Al-O), are summed with the weights of Eq.~(\ref{eq:methods_pair_weights}).
The floor $\mathcal{L}^0_{\epsilon, \nu}$ is the median $W_1$ of 200 random samples with $N_{\nu}^{\rm init}$ environments of the reference.
Each reference contains at least seven times more atoms than its slab; therefore, the term $1 / N_{\nu}$ in Eq.~(\ref{eq:methods_mmd_floor}) dominates, and the floor changes approximately as $1 / N_{\nu}$ when atoms enter or leave the slab, which is accounted for by the factor $N_{\nu} / N_{\nu}^{\rm init}$ in Eq.~(\ref{eq:methods_graded_loss}).
The floor of $W_1$ changes more slowly, and is kept constant (at the end of the generation, $N_{\nu} / N_{\nu}^{\rm init}$ is between 0.97 and 1.09).

The average densities and coordination numbers of the slabs, and the $W_1$ of their MACE site energies in Sec.~\ref{sec:generation}, exclude the 5~\AA{} closest to the periodic boundary, where the densest slab is next to the lightest.
The slopes of the density are linear fits of $\rho(z)$ between 5 and 65~\AA.
The first term of Eq.~(\ref{eq:methods_graded_loss}) is 1.1-2.2 in the slabs at the end of the generation, and 1.4-13 after the relaxation, where the highest value is that of the densest slab.

\section{Simulations of the liquids}
\label{sec:methods_liquids}

All MD simulations of the liquids were run at constant volume and temperature, with 2000 atoms in a cubic periodic cell, at the densities given in Sec.~\ref{sec:temperature}.
The LJ liquid, described by the energy $\epsilon_{\rm LJ}$ and the length $\sigma_{\rm LJ}$ of its potential, was simulated with LAMMPS (\url{https://www.lammps.org})~\cite{thompson_lammps_2022} and a shifted-force cutoff of $2.5\,\sigma_{\rm LJ}$~\cite{saw_structure_2021}; with the unit of time $\tau_{\rm LJ} = \sigma_{\rm LJ} \sqrt{m / \epsilon_{\rm LJ}}$, where $m$ is the mass of an atom, the time step is $0.0023\,\tau_{\rm LJ}$ at the source temperature, and scales approximately as $1/\sqrt{T}$.
Each simulation starts from an fcc crystal with vacancies, which is melted at $T = 10\,\epsilon_{\rm LJ}/k_B$ for $20\,\tau_{\rm LJ}$, and is then equilibrated at the chosen temperature for at least $50\,\tau_{\rm LJ}$; the temperature is controlled with a Nos\'e-Hoover thermostat with a damping time of $0.2\,\tau_{\rm LJ}$.
We used five independent source simulations with 3000 configurations each, saved every $0.4\,\tau_{\rm LJ}$, and one simulation at each of the 14 target temperatures between 1.2 and $10\,\epsilon_{\rm LJ}/k_B$ with 200 configurations, spread evenly over $2000\,\tau_{\rm LJ}$.
The site energy of an atom is half of the sum of its pair energies, and its descriptor $\bm{q}$ is the histogram of the distances to its neighbors between 0.81 and $3.49\,\sigma_{\rm LJ}$, in bins of $0.02\,\sigma_{\rm LJ}$.

Liquid carbon was simulated with GPUMD~\cite{fan_gpumd_2022}, a time step of 0.5~fs, and a neuroevolution potential (NEP)~\cite{fan_combining_2024,nepdata_repository} trained on the dataset of the GAP-20 potential~\cite{rowe_accurate_2020}.
Each simulation starts from a structure with random positions, relaxed with the NEP, which is melted at 8000~K for 20~ps, and is then equilibrated at the chosen temperature for 163~ps; the temperature is controlled with a Nos\'e-Hoover chain thermostat with a time constant of 100~fs.
We then saved one configuration every 0.5~ps: 200 in the source simulation at 6000~K and at each target temperature (every 500~K from 4500 to 8000~K), and 500 in a second, independent simulation at 6000~K, which is the MD reference at this temperature [Figs.~\ref{fig:algorithm_explanation}(e) and \ref{fig:thermodynamic_figure}(b)].
In the source simulation, we also saved the total potential energy and the virial every 25~fs (3981 values), and used them for the average energy and the internal-pressure term in $E(y)$ [Eq.~(\ref{eq:methods_internal_pressure_term})], and for the potential energies predicted by WC and MX1.
The site energies and the descriptors (67 components) of the atoms are calculated with the same NEP, using calorine~\cite{lindgren_calorine_2024}.
Two carbon atoms are considered bonded if they are closer than 1.94~\AA, near the first minimum of the RDF of the liquid; this cutoff is larger than the 1.8~\AA{} used for disordered solid carbon~\cite{iwanowski_bond-network_2025}.
We count primitive rings, i.e., rings that cannot be decomposed into two smaller rings~\cite{yuan_efficient_2002}.

The error of an RDF is $[\int dr \, (g - g_{\rm MD})^2]^{1/2}$, calculated from 0 to 7~\AA{} for liquid carbon, and from 0.81 to $3.49\,\sigma_{\rm LJ}$ for the LJ liquid; at shorter distances, the source contains only a few pairs, and the prediction of PT can diverge. For the LJ liquid, the error is averaged over the five source simulations, and that of env.~E is lower than that of PT for each of them.

\section{Environment energy}
\label{sec:lae_thermodynamic_energy}

Here, we derive Eq.~(\ref{eq:environment_reweighting}) and explain how we calculate the environment energy $E(y)$; the other methods of Fig.~\ref{fig:thermodynamic_figure} follow from the same equations.
For a configuration $\bm{x}$ with potential energy $U(\bm{x})$ at inverse temperature $\beta$, the thermodynamic average of a quantity $X(\bm{x})$ is
\begin{equation} \label{eq:methods_boltzmann_average}
  \langle X \rangle_{\beta} = \frac{1}{Z_{\beta}} \int d{\bm{x}} X(\bm{x}) e^{-\beta U(\bm{x})} ; \quad Z_{\beta} = \int d{\bm{x}} e^{-\beta U(\bm{x})} ,
\end{equation}
and its derivative with respect to $\beta$ is a covariance with the energy~\cite{monroe_extrapolation_2020,mahynski_predicting_2018}:
\begin{equation} \label{eq:methods_fluctuation_derivative}
\begin{split}
  \frac{\partial \langle X \rangle_{\beta}}{\partial \beta}
  &= - \langle X U \rangle_{\beta} + \langle X \rangle_{\beta} \langle U \rangle_{\beta} \\
  &\equiv - {\rm Cov}(X, U)_{\beta} = - \langle X \delta U \rangle_{\beta} ,
\end{split}
\end{equation}
with $\delta U(\bm{x}) = U(\bm{x}) - \langle U \rangle_{\beta}$.
Setting $X = \delta_{Y=y}$, which is 1 if $Y = y$ and 0 otherwise, gives the derivative of the probability that a variable $Y$ takes the value $y$ (or of its probability density, if $Y$ is continuous):
\begin{equation} \label{eq:methods_distribution_derivative}
  \frac{\partial P_{\beta}(y)}{\partial \beta} =
  - \langle \delta_{Y=y} \delta U \rangle_{\beta} = - P_{\beta}(y) \, \langle \delta U \rangle_{y, \beta} ,
\end{equation}
where $\langle \cdot \rangle_{y, \beta}$ is the average over the configurations in which $Y = y$.
At the source inverse temperature $\beta_0 = 1/(k_B T_0)$, we denote this conditional average with $E(y) = \langle \delta U \rangle_{y, \beta_0}$; for the local environment of an atom, $y = (\epsilon, \bm{q})$, it is the environment energy.
Hence, the logarithm of $P_{\beta}(y)$ changes with the slope $-E(y)$, and keeping this slope constant and the distribution normalized gives Eq.~(\ref{eq:environment_reweighting}).
We keep only the first order in $\Delta \beta = \beta - \beta_0$, since the second order was found to greatly increase the uncertainty of the RDF of liquid water, even with ten times more simulation time~\cite{monroe_extrapolation_2020}.

Estimating $E(y)$ for every environment directly from the energy fluctuations is noisy with limited source data; we therefore model it, to reduce the variance of the predictions.
The simplest model treats the environments as independent, $E(y) = \epsilon - \langle \epsilon \rangle_{\beta_0}$, i.e., it neglects how $y$ changes the energies of the other atoms, and therefore predicts, e.g., that the fraction of atoms with four neighbors in liquid carbon increases on cooling, while it decreases in MD (Sec.~\ref{sec:temperature}).
In env.~E, we split the cell with volume $V$ into a region around an atom with environment $y$, which has on average $N_{\rm reg}(y)$ atoms with the energy $U_{\rm reg}(y)$ in a volume $V_{\rm reg}$, and the rest of the cell:
\begin{equation} \label{eq:methods_box_energy}
  \langle U \rangle_{y, \beta_0} = U_{\rm reg}(y) + \left[ N - N_{\rm reg}(y) \right] u(\rho) .
\end{equation}
Here, we assume that $y$ affects the rest of the cell only through the number of atoms that the region takes from it: the rest is bulk material at $\beta_0$ with the energy per atom $u(\rho)$ at its own number density $\rho = [N - N_{\rm reg}(y)] / (V - V_{\rm reg})$.
Since the average energy of the liquid with the density $\rho_0 = N/V$ is $\langle U \rangle_{\beta_0} = N u(\rho_0)$, the environment energy is $E(y) = \langle U \rangle_{y, \beta_0} - N u(\rho_0)$, and to first order in $\rho - \rho_0$ (see SM Sec.~\ref{ssec:thermodynamic_reweighting_proofs})
\begin{equation} \label{eq:methods_environment_energy}
  E(y) \approx U_{\rm reg}(y) - N_{\rm reg}(y) \, u(\rho_0) - a_{\rho_0} \left[ N_{\rm reg}(y) - \rho_0 V_{\rm reg} \right] ,
\end{equation}
i.e., the energy of the region relative to the same number of atoms in the bulk, corrected for the change of the density of the rest of the cell.
The internal-pressure term $a_{\rho_0}$ (the configurational internal pressure divided by $-\rho_0$) measures how the energy per atom depends on the density, and follows from the fluctuations in the source simulation,
\begin{equation} \label{eq:methods_internal_pressure_term}
  a_{\rho_0} = \rho_0 \left. \frac{\partial u}{\partial \rho} \right|_{\rho = \rho_0} = \frac{1}{N} \left[ \langle \mathcal{W} \rangle_{\beta_0} - \beta_0 {\rm Cov}(\mathcal{W}, U)_{\beta_0} \right] ,
\end{equation}
where $\mathcal{W} = - V \partial U / \partial V$ is the virial, with the atomic positions scaled together with the cell; this equation also follows from Eq.~(27) of Ref.~\cite{monroe_extrapolation_2020}, with $X = U$ and their virial equal to $3 \mathcal{W}$.

To calculate $E(y)$, we sum the energies and the number of atoms in the region around every atom $i$ of the source configurations,
\begin{equation} \label{eq:methods_region_sums}
  U_{{\rm reg}, i} = \sum_{j} s(r_{ij}) \, \epsilon_j , \quad N_{{\rm reg}, i} = \sum_{j} s(r_{ij}) ,
\end{equation}
where the sums include atom $i$, and $s(r)$ decreases smoothly from 1 to 0 between $R' - \Delta$ and $R'$, as $1 - 3 t^2 + 2 t^3$ with $t = (r - R' + \Delta) / \Delta$.
We then insert them into Eq.~(\ref{eq:methods_environment_energy}), and fit the result with a single linear regression (ordinary least squares) as a function of $\epsilon$ and the components of $\bm{q}$, using all atoms of a source simulation (6\,000\,000 environments for the LJ liquid and 400\,000 for carbon); the regression averages over atoms with similar environments, and its value for each environment is used as $E(y)$ in Eq.~(\ref{eq:environment_reweighting}).
The constant terms, e.g., the volume $V_{\rm reg}$, which is the same for all atoms, are removed by the normalization.
Env.~E then predicts the average of any quantity that can be assigned to a local environment, e.g., the site energy of its central atom, the distances from this atom to its neighbors, or the angles between its bonds, as an average over the source environments with the weights $e^{-\Delta \beta E(y)}$; a ring is divided equally between the environments of its atoms.
The radius $R'$ is $6\,\sigma_{\rm LJ}$ for the LJ liquid and 7~\AA{} for carbon, and the width $\Delta$ is $2\,\sigma_{\rm LJ}$ and 3~\AA, respectively (see SM Sec.~\ref{ssec:reweighting_numerics} for details of the fit); the descriptor extends to $3.49\,\sigma_{\rm LJ}$ and 7~\AA.

The other methods of Fig.~\ref{fig:thermodynamic_figure} differ in the variable $y$ and in the estimate of $E(y)$.
For WC, $y$ is the whole configuration $\bm{x}$, and $E(\bm{x}) = \delta U(\bm{x})$.
For PT~\cite{piskulich_temperature_2020,saw_structure_2021}, $y$ is the distance $r$ between two atoms, $E(r)$ is estimated directly as the average of $\delta U$ over all pairs at this distance, and the distribution is not normalized; at short distances, $E(r)$ rests on a few pairs.
MX1 is Eq.~(\ref{eq:methods_fluctuation_derivative}) truncated at first order, $\langle X \rangle_{\beta} \approx \langle X \rangle_{\beta_0} - \Delta \beta \, {\rm Cov}(X, U)_{\beta_0}$, and applies to the average of any function of the coordinates, e.g., histograms of pair distances, bond angles~\cite{monroe_extrapolation_2020} and cluster sizes~\cite{mahynski_predicting_2018}.
We apply it to the potential energy, and to the numbers of bond angles (in bins of $1^\circ$) and of rings (of each size) in a configuration; the extrapolated numbers of bond angles are then divided by their sum~\cite{monroe_extrapolation_2020}, while rings are counted per atom, since their total changes with temperature.
In contrast to Eq.~(\ref{eq:environment_reweighting}), whose exponential is always positive, a linear extrapolation can give a negative number: at 4500~K, MX1 is negative in 16 of the 180 bins of the bond angles, which we include in the sum and do not correct.
To estimate the standard error of an MX1 prediction, we divide the 200 source configurations into 20 blocks of 10 consecutive configurations, and repeat the prediction 20 times, each time leaving out a different block; the standard error follows from how much these predictions $X_b$ differ from their average $\bar{X}$, as $\left[ \frac{19}{20} \sum_{b=1}^{20} (X_b - \bar{X})^2 \right]^{1/2}$ (jackknife method).

\section{Size of the environments and sampling}
\label{sec:methods_sampling}

To estimate how many samples of the source a prediction effectively uses, we calculate the normalized effective sample size (ESS)~\cite{grenioux_boltzmann_2026} (normalized participation ratio~\cite{edwards_numerical_1972}) from the weights $w_i$,
\begin{equation} \label{eq:normalized_ess}
  {\rm ESS} = \frac{1}{n} \frac{\left(\sum_{i=1}^{n} w_i\right)^2}{\sum_{i=1}^{n} w_i^2} ,
\end{equation}
where $n$ is the number of samples, i.e., environments (env.~E), pairs (PT) or configurations (WC). The ESS lies between $1/n$ and 1, and equals 1 for uniform weights.
Since the environments of neighboring atoms are correlated, $n \, {\rm ESS}$ is not the number of independent samples; nevertheless, the statistics of the environments improve with the size of the system, as every atom provides one.
The ESS does not measure the accuracy of a prediction: for liquid carbon at 4500~K, the ESS of PT is 0.993, but its RDF is less accurate than without reweighting (error of 0.35 compared to 0.26~\AA$^{1/2}$, see SM Fig.~\ref{fig:thermodynamic_si4}), which can be at least partly due to sampling noise in $E(r)$.

The ESS decreases with the size of the variable $y$.
Reweighting from the source distribution $P_{\beta_0}$ to the target distribution $P_{\beta}$ assigns to each source sample the weight $w = P_{\beta} / P_{\beta_0}$, and is accurate only if the source contains samples that are typical for the target.
For whole configurations, $\ln w = -\Delta \beta \, U + {\rm const}$; its average over the target, $D = \langle \ln w \rangle_{\beta}$, is the Kullback-Leibler divergence of the target from the source and grows as the number of atoms $N$, while its fluctuations grow only as $\sqrt{N}$, as those of the total energy $U$.
Therefore, for many atoms, the typical samples of the target have $\ln w \approx D$, i.e., they are about $e^{D}$ times less probable in the source, and about $e^{D}$ source samples are needed to find one of them.
Chatterjee and Diaconis~\cite{chatterjee_sample_2017} have proven that about this number of independent samples is both necessary and sufficient for accurate reweighted averages.
If the energies $E$ of the source samples have a Gaussian distribution with standard deviation $\sigma_E$, the weights $e^{-\Delta \beta E}$ give $D = (\Delta \beta \, \sigma_E)^2 / 2$, and
\begin{equation} \label{eq:methods_gaussian_ess}
  {\rm ESS} \approx e^{-(\Delta \beta \, \sigma_E)^2} .
\end{equation}

For whole configurations, $\sigma_E$ is the standard deviation $\sigma_U$ of the total energy, with $\sigma_U^2 = k_B T_0^2 C_V$, where $C_V$ is the configurational heat capacity, which is proportional to the number of atoms away from phase transitions; therefore, the ESS decreases exponentially with the number of atoms.
In our simulation of liquid carbon at 6000~K with 2000 atoms, $\sigma_U = 34.4$~eV over the 200 configurations, and the ESS decreases to $1/e$ (at $|\Delta \beta| \sigma_U = 1$) already 90~K away from the source temperature; at 4500~K, $|\Delta \beta| \sigma_U = 22$, and effectively only one of the 200 configurations is used.
In contrast, for local environments $E(y)$ is calculated from a region of fixed size, and away from phase transitions the correlations between atoms have a finite range, hence $\sigma_E$ does not grow with the number of atoms in a large system.
For env.~E in liquid carbon, $\sigma_E = 1.365$~eV, and Eq.~(\ref{eq:methods_gaussian_ess}) gives an ESS of 0.46 at 4500~K and 0.65 at 8000~K, close to the values of 0.47 and 0.63 in Fig.~\ref{fig:thermodynamic_figure}(b), which are obtained with Eq.~(\ref{eq:normalized_ess}) from the weights of all 400\,000 source environments.
We note that the energies are not Gaussian in every system: in the LJ liquid, the distribution of $E(y)$ has a long tail at high energies, and Eq.~(\ref{eq:methods_gaussian_ess}) does not apply far from the source temperature; at $T = 10\,\epsilon_{\rm LJ}/k_B$ the ESS is only about 0.01, and depends on a few environments (see SM Sec.~\ref{ssec:sm_environment_energy_distribution}).

This improved sampling comes at the price of an approximation: Eq.~(\ref{eq:environment_reweighting}) is exact for whole configurations at any $\Delta \beta$, while for local environments it neglects the change of $E(y)$ with temperature, which, like $\sigma_E$, does not grow with the number of atoms in a large system.
In both cases, reweighting cannot predict configurations or environments that are absent from the source, which in practice limits the predictions from a single source simulation to a single phase.

\end{document}